\newcommand\apjcls{1}
\newcommand\aastexcls{2}
\newcommand\othercls{3}

\newcommand\papercls{\aastexcls}
\documentclass[tighten, times,twocolumn]{aastex62}

\if\papercls \apjcls
\usepackage{apjfonts}
\else\if\papercls \othercls
\usepackage{epsfig}
\usepackage{margin}
\usepackage{times}
\fi\fi
\usepackage{ifthen}
\usepackage{natbib}
\usepackage{bm}
\usepackage{amssymb, amsmath}
\usepackage{appendix}
\usepackage{etoolbox}
\usepackage[T1]{fontenc}
\usepackage{paralist}
\usepackage{newtxtext,newtxmath}
\usepackage{hyperref}
\if\papercls \apjcls 
\newcommand\aas{\ref@jnl{AAS Meeting Abstracts}}
\newcommand\dps{\ref@jnl{AAS/DPS Meeting Abstracts}}
\newcommand\maps{\ref@jnl{MAPS}}
\else\if\papercls \othercls
\usepackage{astjnlabbrev-jh}
\fi\fi

\if\papercls \aastexcls
\hypersetup{citecolor=blue, 
            linkcolor=blue, 
            menucolor=blue, 
            urlcolor=blue}  
\else
\usepackage[
bookmarks=true,           
bookmarksnumbered=true,   
colorlinks=true,          
citecolor=blue,           
linkcolor=blue,           
menucolor=blue,           
urlcolor=blue,            
linkbordercolor={0 0 1},  
pdfborder={0 0 1},
frenchlinks=true]{hyperref}
\fi

\if\papercls \othercls

\else

\fi

\providecommand{\adsurl}[1]{\href{#1}{ADS}}

\makeatletter
\patchcmd{\NAT@citex}
  {\@citea\NAT@hyper@{%
     \NAT@nmfmt{\NAT@nm}%
     \hyper@natlinkbreak{\NAT@aysep\NAT@spacechar}{\@citeb\@extra@b@citeb}%
     \NAT@date}}
  {\@citea\NAT@nmfmt{\NAT@nm}%
   \NAT@aysep\NAT@spacechar\NAT@hyper@{\NAT@date}}{}{}

\patchcmd{\NAT@citex}
  {\@citea\NAT@hyper@{%
     \NAT@nmfmt{\NAT@nm}%
     \hyper@natlinkbreak{\NAT@spacechar\NAT@@open\if*#1*\else#1\NAT@spacechar\fi}%
       {\@citeb\@extra@b@citeb}%
     \NAT@date}}
  {\@citea\NAT@nmfmt{\NAT@nm}%
   \NAT@spacechar\NAT@@open\if*#1*\else#1\NAT@spacechar\fi\NAT@hyper@{\NAT@date}}
\makeatother

\makeatletter
\DeclareRobustCommand{\lowcase}[1]{\@lowcase#1\@nil}
\def\@lowcase#1\@nil{\if\relax#1\relax\else\MakeLowercase{#1}\fi}
\makeatother

\DeclareSymbolFont{UPM}{U}{eur}{m}{n}
\DeclareMathSymbol{\umu}{0}{UPM}{"16}
\let\oldumu=\umu
\renewcommand\umu{\ifmmode\oldumu\else\math{\oldumu}\fi}

\if\papercls \othercls

\else

\fi

\let\oldsim=\sim
\renewcommand\sim{\ifmmode\oldsim\else\math{\oldsim}\fi}
\let\oldpm=\pm
\renewcommand\pm{\ifmmode\oldpm\else\math{\oldpm}\fi}
\newcommand\by{\ifmmode\times\else\math{\times}\fi}

\newbox{\wdbox}
\renewcommand\c{\setbox\wdbox=\hbox{,}\hspace{\wd\wdbox}}
\renewcommand\i{\setbox\wdbox=\hbox{i}\hspace{\wd\wdbox}}

\newcount\timect
\newcount\hourct
\newcount\minct
\newcommand\now{\timect=\time \divide\timect by 60
         \hourct=\timect Cltiply\hourct by 60
         \minct=\time \advance\minct by -\hourct
         \number\timect:\ifnum \minct < 10 0\fi\number\minct}

\catcode`@=11

\newcommand\comment[1]{}

\newcommand\commenton{\catcode`\%=14}

\renewcommand\math[1]{$#1$}
\newcommand\mathshifton{\catcode`\$=3}

\let\atab=&
\newcommand\atabon{\catcode`\&=4}

\let\oldmsp=\sp
\let\oldmsb=\sb
\def\sp#1{\ifmmode
           \oldmsp{#1}%
         \else\strut\raise.85ex\hbox{\scriptsize #1}\fi}
\def\sb#1{\ifmmode
           \oldmsb{#1}%
         \else\strut\raise-.54ex\hbox{\scriptsize #1}\fi}
\newbox\@sp
\newbox\@sb
\def\sbp#1#2{\ifmmode%
           \oldmsb{#1}\oldmsp{#2}%
         \else
           \setbox\@sb=\hbox{\sb{#1}}%
           \setbox\@sp=\hbox{\sp{#2}}%
           \rlap{\copy\@sb}\copy\@sp
           \ifdim \wd\@sb >\wd\@sp
             \hskip -\wd\@sp \hskip \wd\@sb
           \fi
        \fi}
\def\msp#1{\ifmmode
           \oldmsp{#1}
         \else \math{\oldmsp{#1}}\fi}
\def\msb#1{\ifmmode
           \oldmsb{#1}
         \else \math{\oldmsb{#1}}\fi}

\def\supon{\catcode`\^=7}

\def\subon{\catcode`\_=8}

\def\supsubon{\supon \subon}

\newcommand\actcharon{\catcode`\~=13}

\newcommand\paramon{\catcode`\#=6}

\comment{And now to turn us totally on and off...}

\newcommand\reservedcharson{ \commenton  \mathshifton  \atabon  \supsubon 
                             \actcharon  \paramon}

\catcode`@=12
\reservedcharson

\if\papercls \apjcls

\else

\fi

\newcommand\chisq{\ifmmode{\chi\sp{2}}\else\math{\chi\sp{2}}\fi}
\newcommand\redchisq{\ifmmode{ \chi\sp{2}\sb{\rm red}}
                    \else\math{\chi\sp{2}\sb{\rm red}}\fi}
\newcommand\Teq{\ifmmode{T\sb{\rm eq}}\else$T$\sb{eq}\fi}
\newcommand\mjup{\ifmmode{M\sb{\rm Jup}}\else$M$\sb{Jup}\fi}
\newcommand\rjup{\ifmmode{R\sb{\rm Jup}}\else$R$\sb{Jup}\fi}
\newcommand\msun{\ifmmode{M\sb{\odot}}\else$M\sb{\odot}$\fi}
\newcommand\rsun{\ifmmode{R\sb{\odot}}\else$R\sb{\odot}$\fi}
\newcommand\mearth{\ifmmode{M\sb{\oplus}}\else$M\sb{\oplus}$\fi}
\newcommand\rearth{\ifmmode{R\sb{\oplus}}\else$R\sb{\oplus}$\fi}

\shorttitle{WD+BD Li-pollution}
\shortauthors{M. Castro-Tapia}

\begin{document}

\title{A Post-common envelope Brown Dwarf survivor can explain the Lithium Pollution in the White Dwarf J2317+1830}

\author{Matias Castro-Tapia}
\affiliation{\rm Department of Physics and Trottier Space Institute, McGill University, Montreal, QC H3A 2T8, Canada}
\email{matias.castrotapia@mail.mcgill.ca}



\begin{abstract}
White Dwarf J231726.74+183052.75 (WD J2317+1830) is the most massive of seven polluted WDs with lithium (Li) in their atmospheres and the only one with infrared (IR) excess. Previous works propose that WD J2317+1830 accreted very Li-rich continental crust or material from a very old population. These theories become inaccurate when compared with known continental crust features or when comparing the WD age with the hypothetical old population it should come from. In this work, we propose that the progenitor of WD J2317+1830 experienced Li-enrichment during the time-pulsating asymptotic giant branch (TP-AGB); therefore, if a brown dwarf (BD) companion accretes this material during common-envelope evolution (CEE) while helping eject the envelope, such a companion could have polluted WD J2317+1830. We demonstrate that a $\gtrsim13M_{J}$ BD companion can provide enough energy for envelope ejection during CEE if recombination energy contributes significantly. We show that the accretion rate in WD J2317+1830 is probably below what is expected from Roche Lobe overflow. Using the detected abundances of Li, sodium (Na), and calcium (Ca), we show that an accretion rate of a few $10^{10}\ \rm{g\ s^{-1}}$ can reproduce the observations when considering a progenitor metallicity of $\rm{[Fe/H]}=-1.5$. This metallicity is more consistent with the estimated age and kinematic features of WD J2317+1830 and is 1 to 2 orders of magnitude higher than the one invoked by the old population material hypothesis. Comparing synthetic photometry to WD J2317+1830 data, we show that a WD+BD model fits well, with a BD companion of $13$--$28M_{J}$.
\end{abstract}


\section{Introduction}
White dwarfs (WDs) are the compact remnants of stars with initial masses $<8$-$12M_{\odot}$. WD masses range from $\lesssim0.4$--$1.4M_{\odot}$ and their radius resemble those of Earth-like planets. As a consequence, they have very high surface gravities that deplete elements heavier than hydrogen (H) and helium (He) from their atmospheres on timescales of days to a few million years due to gravitational settling \citep{Koester2009}. WDs cool in orders of billions of years, and models predict that, if cooler than $T_{\rm{eff}}\lesssim30000\ \rm{K}$ \citep[otherwise radiative levitation can sustain some heavy elements,][]{Chayer1995}, we can expect at most H and He on their surfaces, and up to carbon (C) if their convective envelopes are able to penetrate deep enough to mix up some of the material in the inner layers \citep[e.g.,][]{Blouin2023}. However, between $25$--$50\%$ of WDs show some level of heavy-element signatures (even heavier than C) in their atmospheres for different $T_{\rm{eff}}$ and ages \citep[e.g.,][]{Zuckerman2010, Williams2024}.

Heavy-element pollution in WD atmospheres is a direct proof of the long-term survivability of planetary systems since the accretion of debris around WDs can easily explain this feature \citep[e.g.,][]{Koester2014, Veras2017, Veras2019}. This is further confirmed by ongoing accretion evidence, such as infrared excess associated with a debris disk \citep[e.g.][]{XuJura2012, MadurgaFavieres2024}, and transit and ongoing disruption of debris \citep[e.g.][]{Vanderbosch2021, Bhattacharjee2025}. Additionally, comparing the observed metal abundances with internal mixing processes in the WD allows determining the nature of the accreted material \citep[e.g.,][and references therein]{Harrison2018, Buchan2025}.

In some cool WDs with $T_{\rm{eff}}<5000\ \rm{K}$, metal pollution appears as the most prominent or only chemical feature in their atmosphere, which makes them exceptional evidence of planetary debris accretion, as their atmosphere should show almost no absorption lines otherwise \citep{Blouin2018}. While many elements have been detected in such systems, only seven WDs have evidence of lithium (Li) in their atmospheres \citep{Kaiser2021, Hollands2021, Elms2022, Kaiser2025}. Among these Li-polluted objects, WD J231726.74+183052.75 (hereafter WD J2317+1830) is the most massive, with computed values from $1.0$ to $1.08M_{\odot}$ \citep{Hollands2021, Bergeron2022, OBrien2024, Kaiser2025}, the only one with infrared excess \citep{Hollands2021}, and the one with the second highest measured Li/calcium ratio $\log{(\rm{Li/Ca})}$ \citep[without considering upper limits in Li, see][]{Elms2022}.

The origin of the accreted material in WD J2317+1830 is hard to reconcile with regular rocky material or CI chondrites. \citet{Hollands2021} have proposed that WD J2317+1830 has accreted some Li-rich continental crust material. However, \citet{Kaiser2025} argue that crust material with such a Li-rich content might be available only in a very small fraction of a rocky object, and instead propose that the accreted object originated in primordial gas in a very metal-poor environment.

Li abundances are hard to interpret in stellar objects, as their abundance predicted from Big Bang Nucleosynthesis models \citep{PlanckCollaboration2016} is depleted due to stellar nuclear burning and mixing produced by many physical processes \citep[e.g.][and references therein]{MichaudCharbonneau1991, TayarJoyce2022, AguileraGomez2023}. As a consequence, planetary objects do not reflect the same abundance as their host stars \citep[e.g., in the Solar System, see][]{Lodders2020}. \citet{Kaiser2025} takes this argument to backtrack the Li abundance of planetary objects formed in primordial gas down to very low metallicity, and found that the accreted material in WD J2317+1830 must have formed in an environment with metallicity $-3.5\lesssim\rm{[Fe/H]}\lesssim -2.5$.

Li can still be produced during the recent history of the universe by, for example, supernovae enriching the interstellar medium \citep{Vangioni-Flam2000}. This mostly affects metallicities closer to solar; \citet{Kaiser2025} argued that this might lead only to a $\log{(\rm{Li/Ca})}$ difference of up to $\sim0.5$ at solar metallicity and smaller for metal-poor objects. Then, the most plausible explanation would be that WD J2317+1830 accreted an object that resembles the high $\log{(\rm{Li/Ca})}$ of a very old population. WD J2317+1830 has reported thick disk to halo-like kinematics and a total age of $\lesssim8$--$10\ \rm{Gyr}$ \citep{Hollands2021, Elms2022, Kaiser2025}. This would make this object extremely rare, since Milky Way objects with metallicities  $-3.5\lesssim\rm{[Fe/H]}\lesssim -2.5$ are on average $\gtrsim12\ \rm{Gyr}$ or older \citep[e.g.,][]{Bensby2014, Miranda2016, Giribaldi2025}, and only a few to none objects have been reported to be younger than $10\ \rm{Gyr}$ with such metal-poor compositions \citep[e.g.,][]{Bonaca2020, Carter2021, Plotnikova2022}.

While Li is mostly depleted in stars, its production occurs in their interior as part of the proton-proton chain through the reactions $\rm{^{3}He(\alpha,\gamma)^{7}Be}$ and $\rm{^{7}Be(e^{-},\nu_{e})^{7}Li}$ \citep{CameronFowler1971}; then rapid mixing can transport the Li to cooler zones before it can be destroyed by proton capture $\rm{^{7}Li(p^{+},\alpha)^{4}He}$. Asymptotic giant branch (AGB) stars during the time-pulsating (TP) phase have extended cool convection zones on top of H-burning shells and can show high Li abundances on their surfaces due to this mechanism for a few $10^{5}\ \rm{yr}$ \citep[e.g.,][]{Garcia-Hernandez2007, Garcia-Hernandez2013}. Stellar evolution models show that for Li to be effectively produced and transported, TP-AGB stars in the mass range $\sim 3$--$8 M_{\odot}$ experience surface Li-enrichment \citep[e.g.,][and references therein]{VenturaDAntona2005, VenturaDAntona2008, VenturaDAntona2011, DAntonaVentura2019}. 

Given the initial-to-final mass relation in WDs, the high mass of WD J2317+1830 indicates a progenitor mass of approximately $4$ -- $7M_{\odot}$ \citep{Catalan2008, Cummings2018, Cunningham2024}. This means that during the TP-AGB phase, the progenitor of WD J2317+1830 might have experienced some Li enrichment. However, for this Li-enhancement to have affected the current state of the WD, the Li-rich material must have been retained somewhere before depletion due to proton capture and/or dispersion as ejected during mass loss. \citet{Jenkins2026} recently showed that a substellar body (SB) can change its composition by accreting material from a giant star during common-envelope evolution (CEE). In this work, we propose that an unresolved brown dwarf (BD)-type or gas giant planet object can retain the Li-rich material of the progenitor AGB star during CEE and later pollute WD J2317+1830. 

About $\gtrsim10$ WD+BD and WD+giant planet systems in close orbits that serve as post-CEE candidates have been identified in recent decades \citep[][and references therein]{Maxted2006, Burleigh2006, Casewell2012, Steele2013, Littlefair2014, Parsons2017, Casewell2018, Gansicke2019, vanRoestel2021, Hallakoun2023, French2024, deWit2026}. Some of these systems are classified as cataclysmic variables (CVs), believed to descend from a main-sequence (MS)+WD system; but new evidence points towards a formation from CEE with a BD \citep[see][]{Belloni2026}. Other WD+BD systems show evidence of accretion rates similar to those predicted in polluted WDs ($\sim10^{8}$--$10^{10}\ \rm{g\ s^{-1}}$), suggesting some wind activity or magnetism \citep[e.g.,][]{Farihi2017, Longstaff2019}. WD+BD systems are rare, but still expected to make up $\sim 0.1\%$--$1\%$ of the locally observed WDs \citep[e.g., see][]{Burleigh2011, SantosGarcia2026}.

Our hypothesis of a WD+BD that explains the pollution of WD J2317+1830 tries to reconcile the origin of the system with a more typical metallicity $\rm{[Fe/H]}\gtrsim -1.5$ of stars younger than $10\ \rm{Gyr}$ while simultaneously explaining the detected abundances of Li, sodium \citep[Na, also shown to be a byproduct of TP-AGB phase, e.g., ][]{Mowlavi1999, VenturaDAntona2005, VenturaDAntona2011} and Ca, and its infrared excess. In Section \ref{sec:evolution} we describe the evolution models of the system from the pre-main sequence, going through the TP-AGB phase, CEE, and cooling and pollution of the WD. In Section \ref{sec:application} we try to constrain the properties of WD J2317+1830 based on our models. We show a kinematic analysis to address the possible origin of the progenitor of the system; then we estimate the accretion rates, demonstrating how our theory fits the detected abundances of the system; and finally, we show how a BD companion can fit the infrared excess of the WD. In Section \ref{sec:discussion} we discuss our results and the limitations of our theory.
\begin{figure*}
    \includegraphics[width=0.999\textwidth]{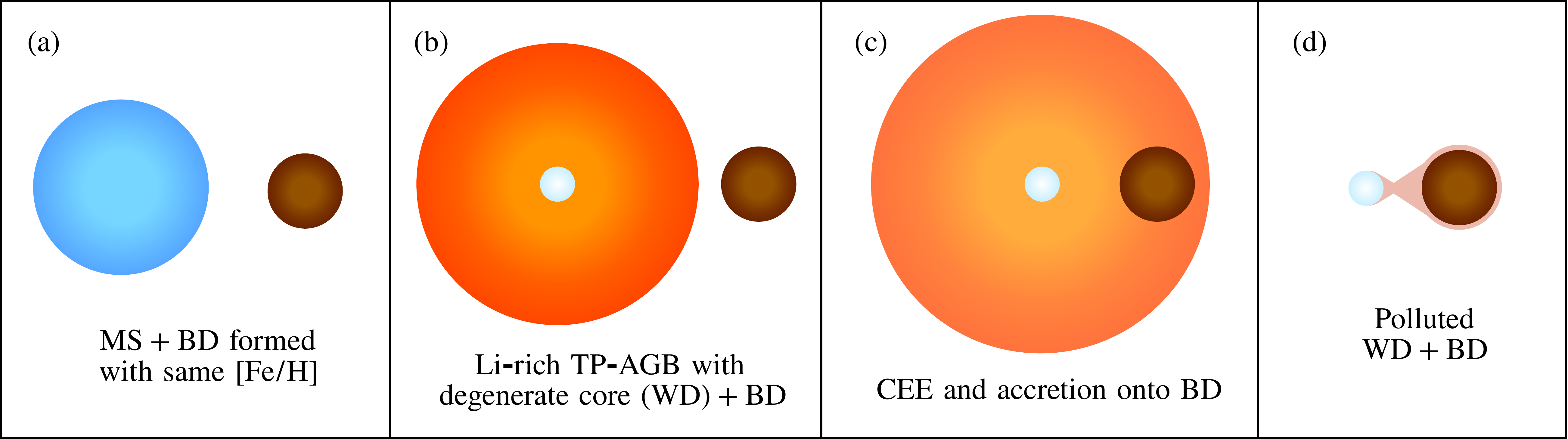}
  \caption{Schematic showing the hypothetical formation of WD J2317+1830 with a BD companion, starting from an initial MS formed with a BD (Panel (a)), evolution of the primary through the TP-AGB where Li-enrichment occurs (Panel (b)), CEE evolution where the BD accretes through BHLA (Panel (c)), and finally, formation of a WD+BD system where the WD gets polluted by the BD at a certain point of the cooling (Panel (d)).
  }
    \label{fig:scheme}
\end{figure*}


\section{Stellar evolution modelling}\label{sec:evolution}
In this Section, we describe the evolution models to apply to WD J2317+1830. A summary of our model is shown in Figure \ref{fig:scheme}: The system starts as an MS+BD (panel (a)); eventually the MS component evolves to the giant phase and gets Li-rich during the TP-AGB (panel (b)); then the BD component is engulfed, and CEE occurs while the BD accretes Li-rich material (panel (c)); finally, the AGB envelope is ejected, forming a WD+BD system that eventually shows pollution on the WD by accretion from the BD (panel (d)). 

We used \texttt{MESA} version r26.04.1 \citep{Paxton2011, Paxton2013, Paxton2015, Paxton2018, Paxton2019, Jermyn2023} to model the different stages of our system, up to the evolved WD phase at which pollution is observed.
\subsection{White Dwarf progenitor evolution}
Since WD J2317+1830 has a measured mass in the range $M_{\rm{WD}}\approx1.00$--$1.08\ M_{\odot}$, which indicates a progenitor MS star mass of $M_{\rm{i}}\approx4.4$--$6.7\ M_{\odot}$ \citep[e.g.,][]{Hollands2021, Kaiser2025}, we run models in such a range of initial masses from the pre-main sequence to the TP-AGB. To account for the most typical metallicities observed in the Milky Way \citep{Buder2019}, for each mass we considered initial metal fractions in the range $\rm{[Fe/H]}=-2.0$--$0.0$. Additionally, we chose a lithium abundance in mass fraction of $X(\rm{^{7}Li})=10^{-9}$, which approximately equals the typical values in the Spite plateau of $\rm{A(Li)}\approx2.2$--$2.3$\footnote{$\rm{A(Li)}=\log{(N_{Li}/N_{H})+12}$} \citep[lower than the BBN and CI chondrites in the Solar System,][]{SpiteSpite1982b, SpiteSpite1982a}.

\begin{figure*}
    \includegraphics[width=0.999\textwidth]{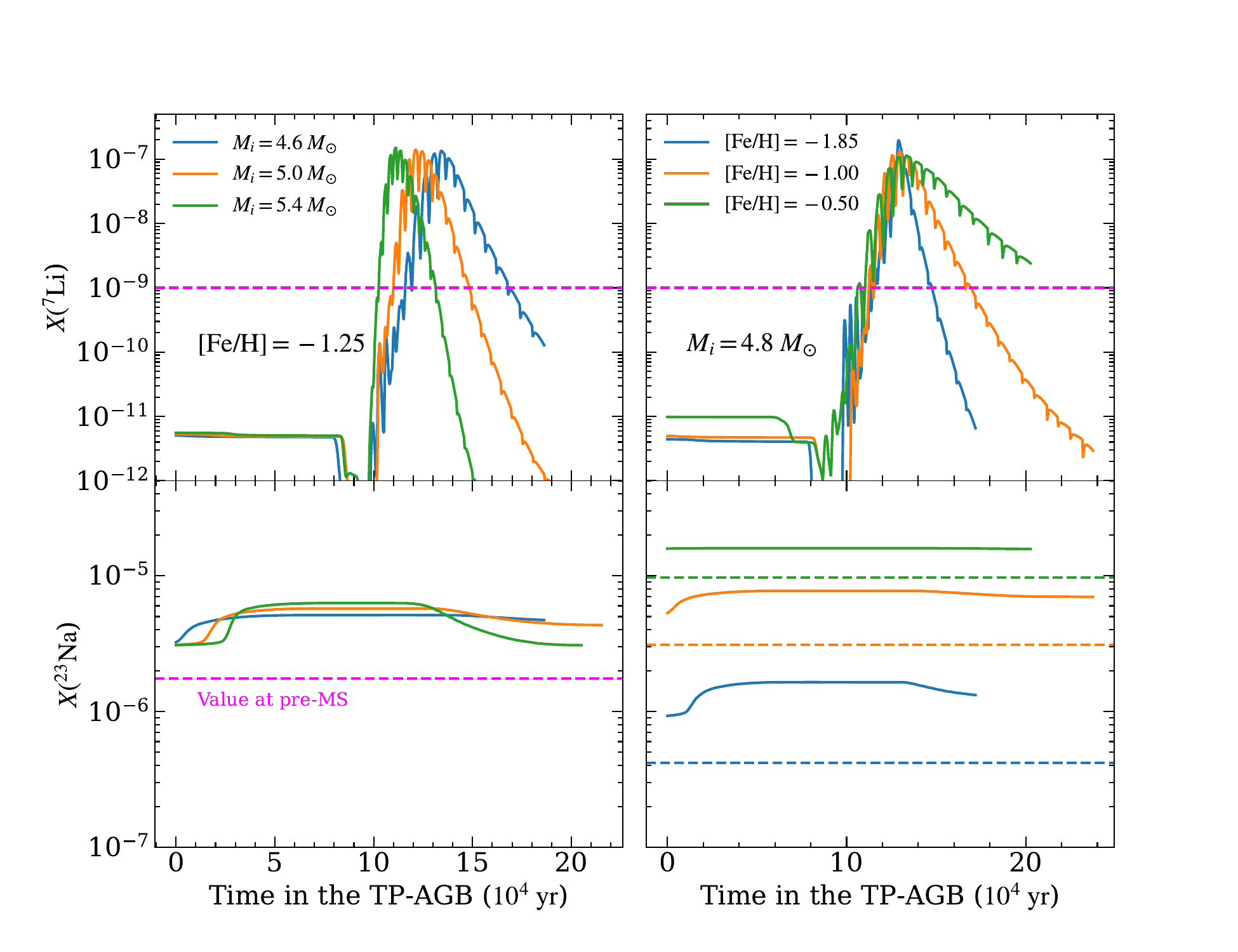}
  \caption{Evolution of surface mass fractions of $\rm{^{7}Li}$ and $\rm{^{23}Na}$ during the TP-AGB for our possible progenitors of WD J2317+1830. The left panels show the cases of different initial masses at a fixed metallicity of $\rm{[Fe/H]=-1.25}$, and the right panels show cases for different metallicities at fixed initial mass $M_{i}=4.8M_{\odot}$. Dashed horizontal lines show the initial mass fractions assumed on the pre-MS.
  }
    \label{fig:tp_agb}
\end{figure*}

Figure \ref{fig:tp_agb} shows the evolution of $X(\rm{^{7}Li})$ and $X(\rm{^{23}Na})$ during the TP-AGB for different initial masses and metallicities in our models. The left panels show three cases of $M_{i}$ at fixed metallicity, and the right panels show three cases of $\rm{[Fe/H]}$ at fixed initial mass. We note that except for the time range at which $X(\rm{^{7}Li})$ is larger than the initial value at the pre-main sequence, there is no mass or metallicity dependence on how much the value can increase, peaking at $X(\rm{^{7}Li})\approx 10^{-7}$. For $X(\rm{^{23}Na})$, we see that the amount in the surface during the TP-AGB is at least a factor of 2 higher than the value at the pre-main sequence for all cases. We do not see a variation depending on metallicity for the difference between the TP-AGB and the pre-MS surface value, but we note a slight increasing variation of $X(\rm{^{23}Na})$ for a higher initial mass, only within a factor of $\lesssim 2$. 

\subsection{Common envelope phase and Brown Dwarf engulfment}\label{sec:CEE}
For each model with different initial mass and metallicity, we take a profile around the age at which the maximum $X(\rm{^{7}Li})$ is reached and analyze the possible engulfment of a gas giant planet or a BD companion. Specifically, we compare the binding energy  $E_{\rm{bind}}$ of the AGB envelope with the change in the orbital energy of the substellar companion $E_{\rm{orb}}$ to establish if the ejection of the envelope is feasible. 

Following \citet{Yarza2023}, we compute using the MESA profiles
\begin{equation}\label{orb}
    E_{\rm{orb}}=-\frac{GM(r)m_{\rm{SB}}}{2r}+\frac{GM_{0}m_{\rm{SB}}}{2r_{0}},
\end{equation}
where $M(r)$ is the enclosed mass of the star at radius $r$ reached by the companion, $m_{\rm{SB}}$ is the mass of the substellar body, and $M_{0}\approx M_{\rm{AGB}}$ is the initial enclosed mass, which we assume as the total mass of the star $M_{\rm{AGB}}$ when the companion is engulfed at the surface of the star at a distance $r_{0}\approx R_{\rm{AGB}}$. The binding energy is computed as 
\begin{equation}\label{Ebind}
    E_{\rm{bind}}=\int_{M(r)}^{M_{0}}\left(-\frac{GM'}{r}+u\right)dM',
\end{equation}
where $u$ is the specific internal energy of the star at the given position. 

\begin{figure}
    \includegraphics[width=0.5\textwidth]{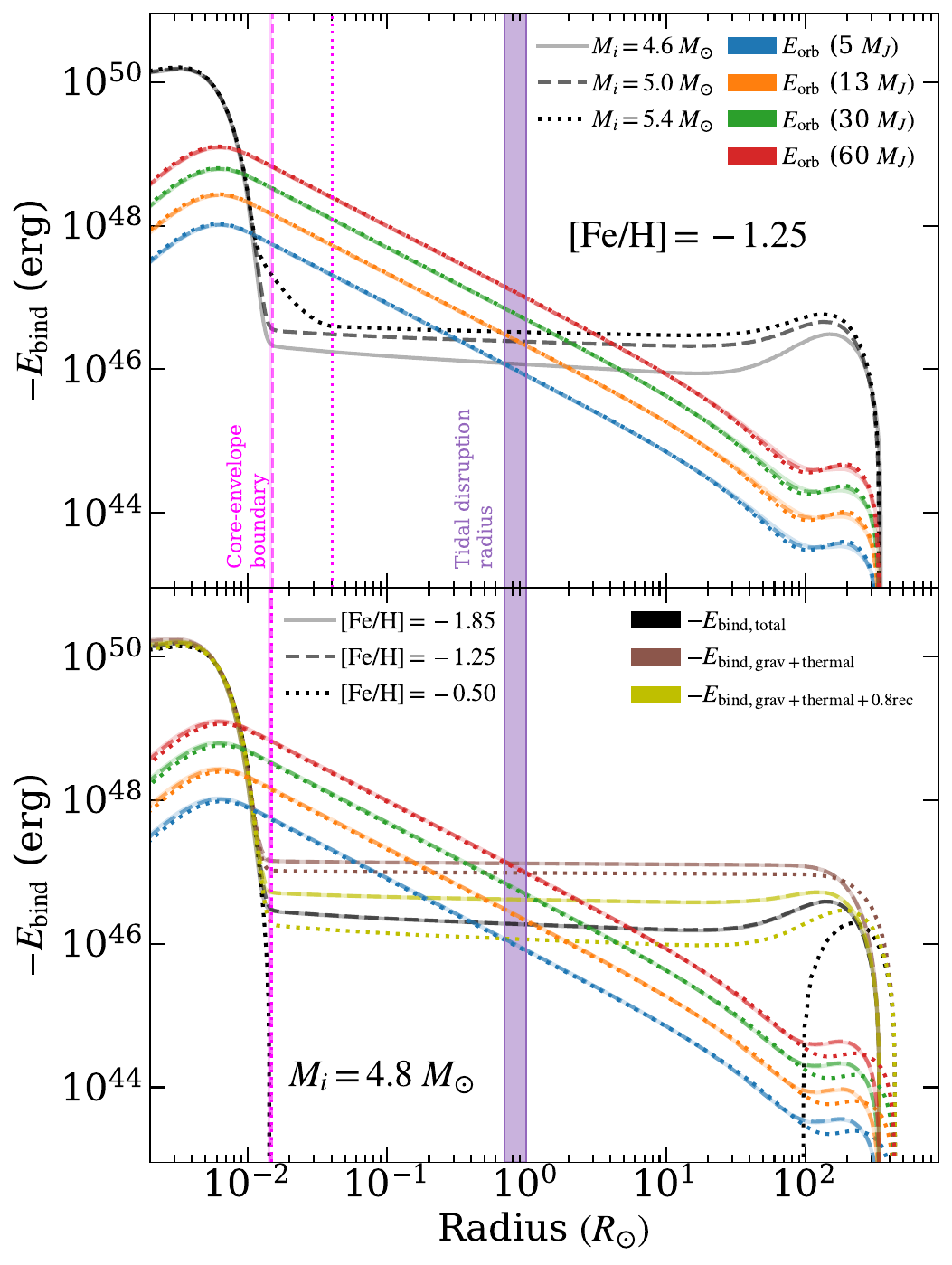}
  \caption{Binding energies (black curves) of our TP-AGB models computed using Equation \eqref{Ebind} compared to the orbital energies for different SB objects (blue, orange, green, and red curves). The top panel shows cases at fixed metallicity $\rm{[Fe/H]}=-1.25$ while the bottom panel show the cases with fixed initial mass $M_{i}=4.8M_{i}$. We also included in the bottom panel cases where the binding energy is modified by no considering the recombination energy in the internal energy $u$ (brown curves), and only a 0.8 fraction of the recombination energy (yellow-green curves). Magenta vertical lines show the core-envelope boundary, defined as where the fraction of H decays to less than 0.1. Purple vertical lines and shaded area show the expected range of $r$ where SB tidal disruption occurs, computed using Equation \eqref{Rl}.
  }
    \label{fig:EbEo}
\end{figure}

\begin{figure}
    \includegraphics[width=0.45\textwidth]{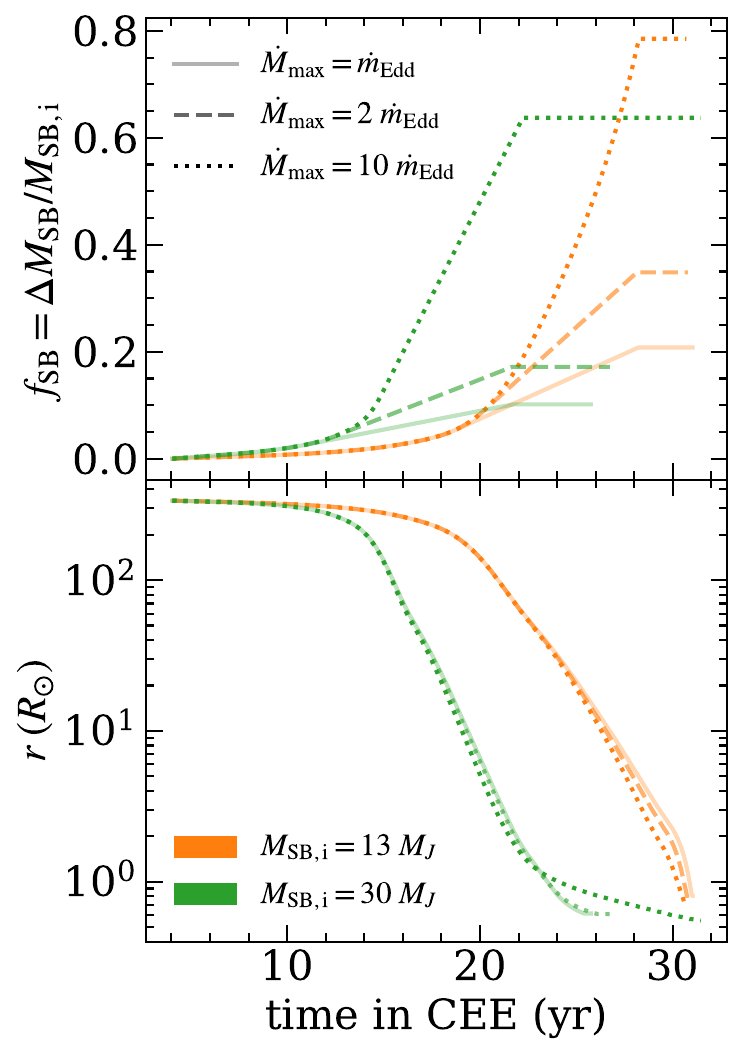}
  \caption{Top panel shows the fraction of increase with respect to the initial mass of an SB as it accretes through BHLA during CEE with an AGB of initial mass $M_{i}=4.8M_{\odot}$ and $\rm{[Fe/H]}=-1.25$. The bottom panel shows the evolution of the orbital separation of the center of the AGB and the SB during spiral-in. Different linestyles represent different maximum accretion limits in terms of the Eddington limit $\dot{m}_{\rm{Edd}}$. 
  }
    \label{fig:CEE}
\end{figure}

\begin{figure*}
    \includegraphics[width=0.999\textwidth]{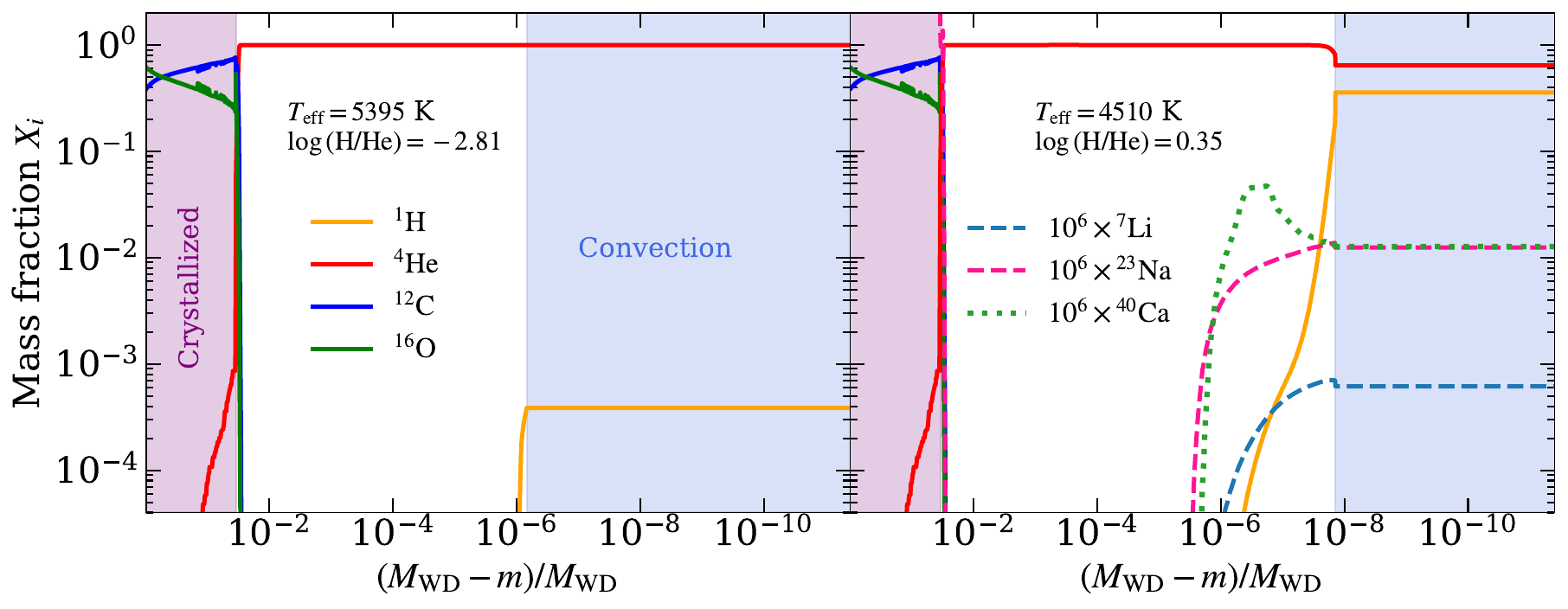}
  \caption{Internal composition and structure of our $1.03M_{\odot}$ WD model at the beginning of accretion (left panel) and after a few $10^{5}\ \rm{yr}$ (right panel) of a hypothetical BD companion at a rate of $10^{12}\ \rm{g\ s^{-1}}$. The composition of the BD contains a mixture of the initial composition in the primordial gas of the system and accreted material from the AGB progenitor of the WD during CEE. For this case, each accreted mass fraction is computed using Equation \eqref{eq:acc_BD} with $f_{\rm{SB}}=0.2$, and abundances from AGB and pre-MS computed from the model with initial parameters $M_{i}=4.8M_{\odot}$ and $\rm{[Fe/H]}=-1.5$.
  }
    \label{fig:convacc}
\end{figure*}

Figure \ref{fig:EbEo} shows $E_{\rm{bind}}$ and $E_{\rm{orb}}$ as a function of $r$ for different initial masses and metallicities of the star, and for four different substellar companion masses. The core-envelope boundary is taken as the position in the AGB where $X(\rm{^{1}H})$ drops below 0.1. We consider that the ejection of the envelope is plausible if at any position the binding energy at the core-envelope boundary fulfills $-E_{\rm{bind,C-E}}<E_{\rm{orb}}$. We see in Figure \ref{fig:EbEo} that for almost all the profiles the binding energy is very flat in radius from the core-envelope boundary, so we can compare $-E_{\rm{bind}}<E_{\rm{orb}}$ at any position $r$. However, the ejection must occur before the SB is tidally disrupted; for the ratio of masses $q=m_{\rm{SB}}/M_{\rm{AGB}}$, we estimated that tidal disruption occurs when the radius of a gas giant or BD $R_{\rm{SB}}\approx1R_{J}$ (since the mass-radius relation is almost flat for these objects, see e.g., \citealt{Chabrier2009}) is approximately the Roche lobe radius $R_{L}$ given by \citep{Eggleton1983}
\begin{equation}\label{Rl}
    R_{L}=\frac{0.49q^{2/3}}{0.6q^{2/3}+\ln(1+q^{1/3})}r.
\end{equation}
We find that for our range of masses, disruption occurs at an almost constant value of the orbital distance $r\approx0.79$-$1R_{\odot}$. While in this first estimation we did not account for the effect of ram pressure, we later use the accretion code of \citet{Jenkins2026} to simulate the engulfment of the SB, which does take into account that effect, and we obtain a similar result.

We find that an SB of at least $M_{\rm{SB}}\approx 13 M_{J}$ is necessary to provide sufficient energy to unbind the envelope before the SB is tidally disrupted. This value marks an approximate mass threshold at which deuterium burning happens \citep[e.g.,][]{Spiegel2011}; therefore, a BD-like companion is more suitable for our theory. For bigger initial masses of the progenitor star, for example in the top panel of Figure \ref{fig:EbEo}, at $M_{i}= 5.4 M_{\odot}$, a $M_{\rm{SB}}\approx 30 M_{J}$ SB is needed. At different initial metallicities for the same $M_{i}$, we see that at $\rm{[Fe/H]}=-0.5$ (and higher), the envelope appears unbound from the core when looking at $-E_{\rm{bind, total}}$. While this could be interpreted as a marginal regime where any SB could provide enough energy to trigger the envelope ejection, we attribute this to the lower gravitational energy in a more extended envelope, and the `latent' ion recombination energy in the equation of state in MESA. Recombination energy has been invoked as an important trigger in CEE to explain close binaries \citep{Ivanova2015, IvanovaNandez2016, Reichardt2020}; however, it remains debated whether all the energy released from recombination actually goes into expanding the envelope \citep[and eventually eject it, e.g.,][]{ZorotovicSchreiber2022}.

In the bottom panel of Figure \ref{fig:EbEo} we added two alternative calculations of the binding energy, the first one assuming no contribution of the recombination energy (brown curves), taking $u=u_{\rm{thermal}}=(3/2)P_{\rm{gas}}/\rho+3P_{\rm{rad}}/\rho$ in Equation \ref{Ebind}, with $P_{\rm{gas}}$ and $P_{\rm{rad}}$ the pressure contributions from the gas and radiation, respectively. The second alternative (yellow-green curves) takes into account that 80\% of the recombination energy provides energy for the envelope unbinding; for this case we used $u=u_{\rm{thermal}}+0.8(u_{\rm{total}}-u_{\rm{thermal}})$. We note that for these alternative versions the envelope does not seem unbound for the highest metallicity shown. We see that in the most conservative case, we need at least an object $M_{\rm{SB}}\gtrsim 60 M_{J}$ to help the envelope to be ejected. Since BDs can burn Li for masses above $\sim 60 M_{J}$ \citep{Nelson1993}, we expect the recombination energy to have some contribution in ejecting the envelope for our theory to be consistent with the Li-pollution of WD J2316+1830.

To simulate the engulfment of the SB, we used the MESA code of \citet{Jenkins2026}, which allows the SB to accrete  via Bondi–Hoyle–
Lyttleton accretion \citep[BHLA][]{HoyleLyttleton1939, BondiHoyle1944, Bondi1952}, while it spirals-in due to drag forces \citep{OConnor2023}. BHLA is subject to different uncertainties, so it might overestimate the amount of accretion if, in its standard formalism, a perfect efficiency ($\epsilon=1$) is considered \citep[see][for a thorough discussion]{Jenkins2026}. We decided to use a fixed value of $\epsilon=0.5$ but let the SB accrete at a maximum of $f_{\rm{Edd}}=$ 1, 2, and 10 times the Eddington limit. The accretion rate is then given by $\min{(\epsilon \dot{M}_{\rm{BHL}},f_{\rm{Edd}}\dot{m}_{\rm{Edd}})}$, and the relevant accretion rates are given as in \cite{Jenkins2026} and \citet{Chamandy2018}
\begin{equation}
    \dot{M}_{\rm{BHL}}=\frac{4\pi G^{2}M^{2}_{\rm{SB}}\rho}{(c_{s}^{2}+v^{2})^{3/2}},
\end{equation}
with $\rho$ the surrounding density, $c_{s}$ the local sound speed, and $v$ the relative velocity of the SB; and
\begin{equation}
   \dot{m}_{\rm{Edd}}=2.1\times 10^{-3} M_{\odot}\ {\rm{yr^{-1}}} \frac{R_{\rm{SB}}}{R_{\odot}}.
\end{equation}
Additionally, accretion occurs only as long as the Bondi radius $R_{B}=2GM_{\rm{SB}}/(c_{s}^{2}+v^{2})$ is larger than the SB radius $R_{\rm{SB}}$.

The top panel of figure \ref{fig:CEE} shows the fraction of increase in mass of the SB $f_{\rm{SB}}=\Delta{M_{\rm{SB}}}/M_{\rm{SB,i}}$ as function of time during CEE, with $\Delta{M_{\rm{SB}}}=M_{\rm{SB}}-M_{\rm{SB,i}}$, and $M_{\rm{SB,i}}$ the initial SB mass. This for the 3 chosen $f_{\rm{Edd}}$ and for intitial masses $13M_{J}$ and $30M_{J}$. We used the stellar model of $M_{i}=4.8M_{\odot}$ and $\rm{[Fe/H]}=-1.25$ as changing  the initial mass and metallicity did not significantly change the results and the maximum $f_{\rm{SB}}$ appears always in the range 0.1 to 1.  The evolution of the spiraling-in ends when the SB is disrupted by reaching the Roche limit or by the effect of ram pressure; we see in the bottom panel of figure \ref{fig:CEE} that the minimum distance $r$ reached by the SB is quite close to our previous estimation of the disruption radius,  getting even to smaller values, $\sim0.5R_{\odot}$, for the $M_{\rm{SB,i}}=30M_{J}$.

\subsection{Post-common Envelope evolution and Pollution}\label{sec:WDpoll}

\begin{figure}
    \includegraphics[width=0.48\textwidth]{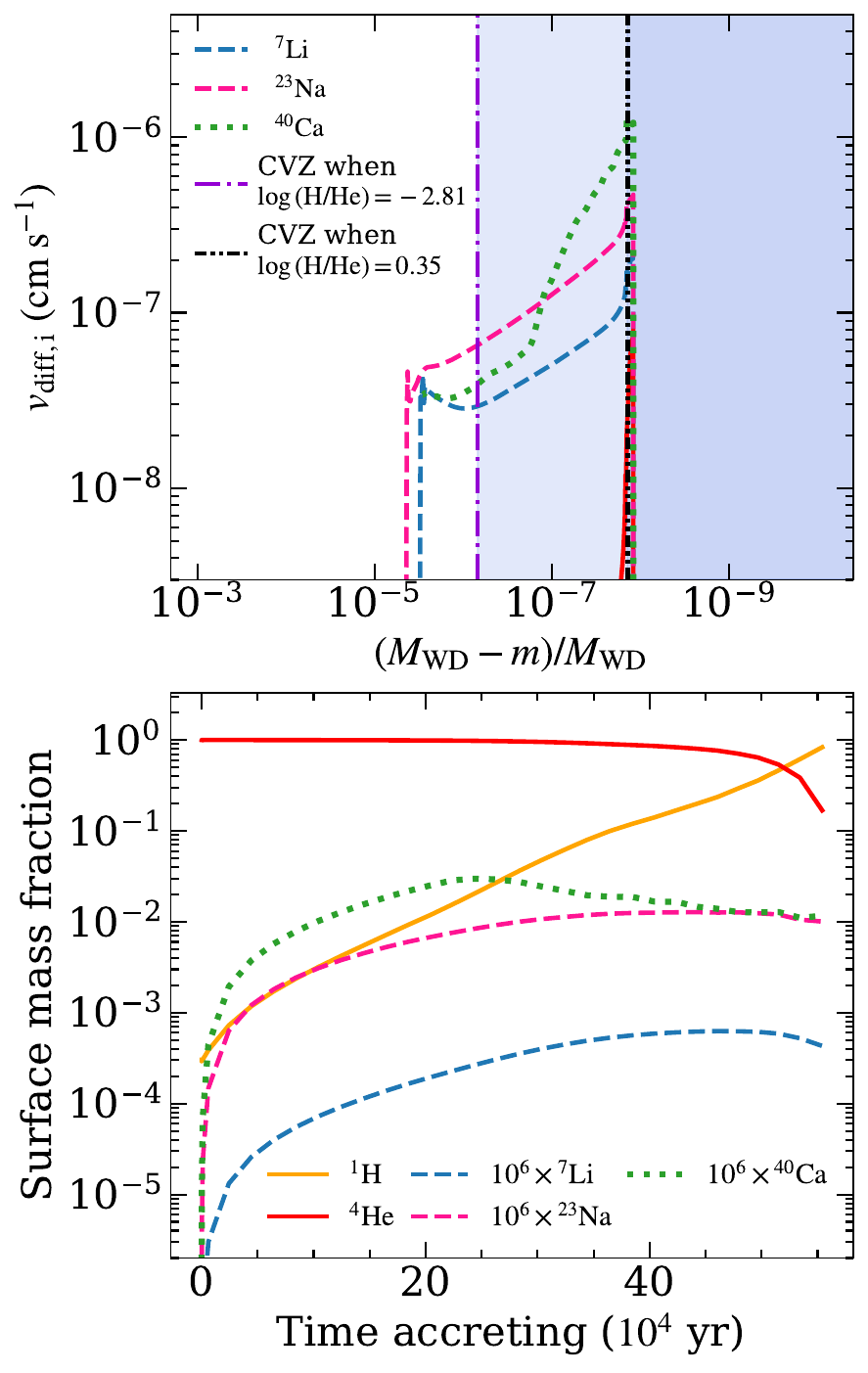}
  \caption{Top panel: Gravitational settling velocities as a function of mass coordinate of the species accreted onto the WD model described in Figure \ref{fig:convacc}. The convection zone for two different stages during accretion is shown with vertical black and purple lines. Bottom panel: Surface mass fraction of the elements accreted onto the WD model described in Figure \ref{fig:convacc} as a function of time.
  }
    \label{fig:vdif}
\end{figure}

To create a representative model of WD J2317+1830 we take the profile around the age at which the Li abundance is peaking of the AGB with initial parameters $M_{i}=4.8\ M_{\odot}$ and $\rm{[Fe/H]}=-1.25$, and we increase the mass loss rate to $\sim10^{-5}\ M_{\odot}\ \rm{yr^{-1}}$ until the mass of the object is close to the core-envelope boundary (Figure \ref{Ebind}). The core size of our different models spans values of $\sim 0.9$--$1 M_{\odot}$; then, for our WD model, we artificially adjust the mass of the leftover core to $M_{\rm{WD}}\approx 1.03 M_{\odot}$, a value between the values reported by \citet{Hollands2021} and \citet{Kaiser2025}. Additionally, the $\log{(\rm{H/He})}$ abundance of WD J2317+1830 suggests that this object has been affected by convective mixing of He with an H-thin atmosphere \citep[e.g.][]{Rolland2018}; we then modified the atmosphere to be He-rich, with $M_{\rm{He}}/M_{\rm{WD}}\approx0.01$ and $M_{\rm{H}}/M_{\rm{WD}}\approx 2\times10^{-10}$. While \citet{Kaiser2025} estimated a one-order-of-magnitude more massive H-layer, our choice was based on assuming that the WD atmosphere must become gradually more H-rich as it accretes from a potential BD companion.

Once the WD formed, we cooled it to an effective temperature slightly higher than the one reported in the literature (a choice we justify later in the text). During the cooling, when the convective zone grew to $M_{\rm{CVZ}}\gtrsim10^{-10}M_{\rm{WD}}$, we relaxed the size of the mass cells $dm$ to be on the order of $dm/M_{\rm{WD}}\approx10^{-10}$, which allows a smoother convergence when the convective zone tries to penetrate into the He-layer. This is justified by the fact that convection zones in very cool WDs might grow to $M_{\rm{CVZ}}\gtrsim10^{-8}M_{\rm{WD}}$, even for H-rich atmospheres \citep[e.g.,][]{BauerBildstein2019}. We also checked that the convection zone grows to $M_{\rm{CVZ}}\gtrsim10^{-6}M_{\rm{WD}}$ near $T_{\rm{eff}}=5000\ \rm{K}$ when taking a pure He atmosphere.

Once cooled, we accreted onto the WD surface material that would resemble the main composition of H, He, Li, Na, and Ca of the BD that accreted during the CEE. If the BD was formed with the same gas as the MS progenitor of the WD, it should initially have approximately the same composition as the pre-MS model. Then, assuming that the BD is fully convective, the mass fraction of each species $X_{i}$ in the BD should change according to the fraction $f_{\rm{SB}}$ of accreted material during CEE as
\begin{equation}\label{eq:acc_BD}
 X_{i}=\frac{X_{\rm{i,preMS}}+f_{\rm{SB}}X_{i,\rm{AGB}}}{1+f_{\rm{SB}}},
\end{equation}
where $X_{\rm{i,preMS}}$ is the mass fraction of the species $i$ in the pre-MS, and $X_{i,\rm{AGB}}$ the corresponding mass fraction in the AGB envelope. Since only H, He, Li, Na, and Ca are detected (no upper limit) in the surface of WD J2317+1830, we added $^{56}\rm{Fe}$ into the remaining fraction of metals accreted onto the WD surface.

Figure \ref{fig:convacc} shows two different composition profiles of the generated WD. The left panel shows a stage where we started accreting material at $\dot{M}_{\rm{acc}}=10^{12}\ \rm{g\ s^{-1}}$ with compositions given by $f_{\rm{SB}}=0.2$ and values at the pre-MS and AGB given by the model with $M_{i}=4.8\ M_{\odot}$ and $\rm{[Fe/H]}=-1.5$; while the right panel shows a more evolved stage of the accretion, after about $10^{5}\ \rm{yr}$. We note that during accretion the surface ratio $\log{(\rm{H/He})}$ and the total fractional mass of H dramatically change. This increase in the H/He ratio in the atmosphere also changes the size of the convection zone. Specifically, the convection zone shrinks almost by two orders of magnitude in mass. This is expected as the temperature gradient depends on the fraction of H and He in the surface, which usually translates into deeper convection zones in He-rich WDs compared to H-rich WDs with similar $T_{\rm{eff}}$ \citep[e.g.][and references therein]{Cukanovaite2019}. 

The effect of the shrinking convection zone directly changes the internal transport of the accreted material. We consider gravitational settling in the radiative zone as material reaches the base of the convection zone. At different depths, the diffusion timescales and velocities change drastically for each element \citep[e.g.][]{Koester2009, BauerBildstein2019}. In a perfect steady state, the ratio of two surface equilibrium abundances $X_{\rm{eq,i}}/X_{\rm{eq,j}}$, for species $i$ and $j$, is different from the accreted abundance ratio $X_{\rm{acc,i}}/X_{\rm{acc,j}}$ by a factor given by the ratio of the diffusion timescales $\tau_{\rm{diff,i}}/\tau_{\rm{diff,j}}$, or $v_{\rm{diff,j}}/v_{\rm{diff,i}}$ in terms of the diffusion velocities \citep{BauerBildsten2018}. For the given convection zone depths, the effect of thermohaline mixing is negligible in our calculations \citep{BauerBildsten2018, BauerBildstein2019}.

The top panel of Figure \ref{fig:vdif} shows the diffusion velocities for Li, Na, and Ca at different depths. The purple dashed-dotted and black dashed-double-dotted lines show the depths at different stages of the evolution. We see that the $v_{\rm{diff,j}}/v_{\rm{diff,i}}$ ratios vary significantly over the shown range of depths. This translates into a not real steady state at constant accretion rate over long timescales. The effect on the surface abundance of  H, He, Li, Na and Ca over a few $10^{5}$ years is shown in the bottom panel of Figure \ref{fig:vdif}. Given the time-dependent nature of the surface abundances as the H/He abundance changes, we mostly rely on the numerical calculations, rather than a $v_{\rm{diff,j}}/v_{\rm{diff,i}}$ ratio that assumes a steady state, when trying to match the observed abundances in the following section. 

\section{Possible origin of WD J2317+1830}\label{sec:application}
The origin of the Li-enriched accreted material in WD J2317+1830 has led to the interpretation that such an object likely originated in a very metal-poor environment, when Li was less depleted \citep{Kaiser2025}. In consequence, the original metallicity of the progenitor of WD J2317+1830 might be at least in the range of $-3.5\leq\rm{[Fe/H]}\leq-2.5$ according to Galactic Li evolution (e.g., \citealt{Fu2015}, and discussion in Sec. 3 of \citealt{Kaiser2025}). However, WD J2317+1830 exhibits kinematic features that mostly resemble thick disk stars \citep{Hollands2021, Elms2022, Kaiser2025}. Such low metallicities are more common among halo stars \citep{Bonifacio2025}. Additionally, the total age of WD J2317+1830 is estimated to be $7\ \rm{Gyr}\lesssim\tau_{\rm{Age}}\lesssim10\ \rm{Gyr}$ (our MESA model falls in the lower limit), depending on the assumed envelope composition, being the upper limit for an H-thick atmosphere \citep{Hollands2021} and the lower limit for an H-thin one \citep{Kaiser2025}. In this age range, stars with $-3.5\leq\rm{[Fe/H]}\leq-2.5$ are rare for the halo \citep[e.g.][]{Plotnikova2022} and nearly absent in the thick disk \citep[e.g.][]{Carter2021}.

In this section, we provide an additional test of the kinematics of WD J2317+1830, and we compare with nearby MS stars to address how mixed the Milky Way populations (thin disk, thick disk, halo) are in its surroundings. We later provide an example showing that if the hypothesis that a BD companion polluted WD J2317+1830 is correct, the system could originate at a higher metallicity, which might be more common for a highly likely thick disk star or a relatively young halo star.
\begin{figure*}
    \includegraphics[width=0.999\textwidth]{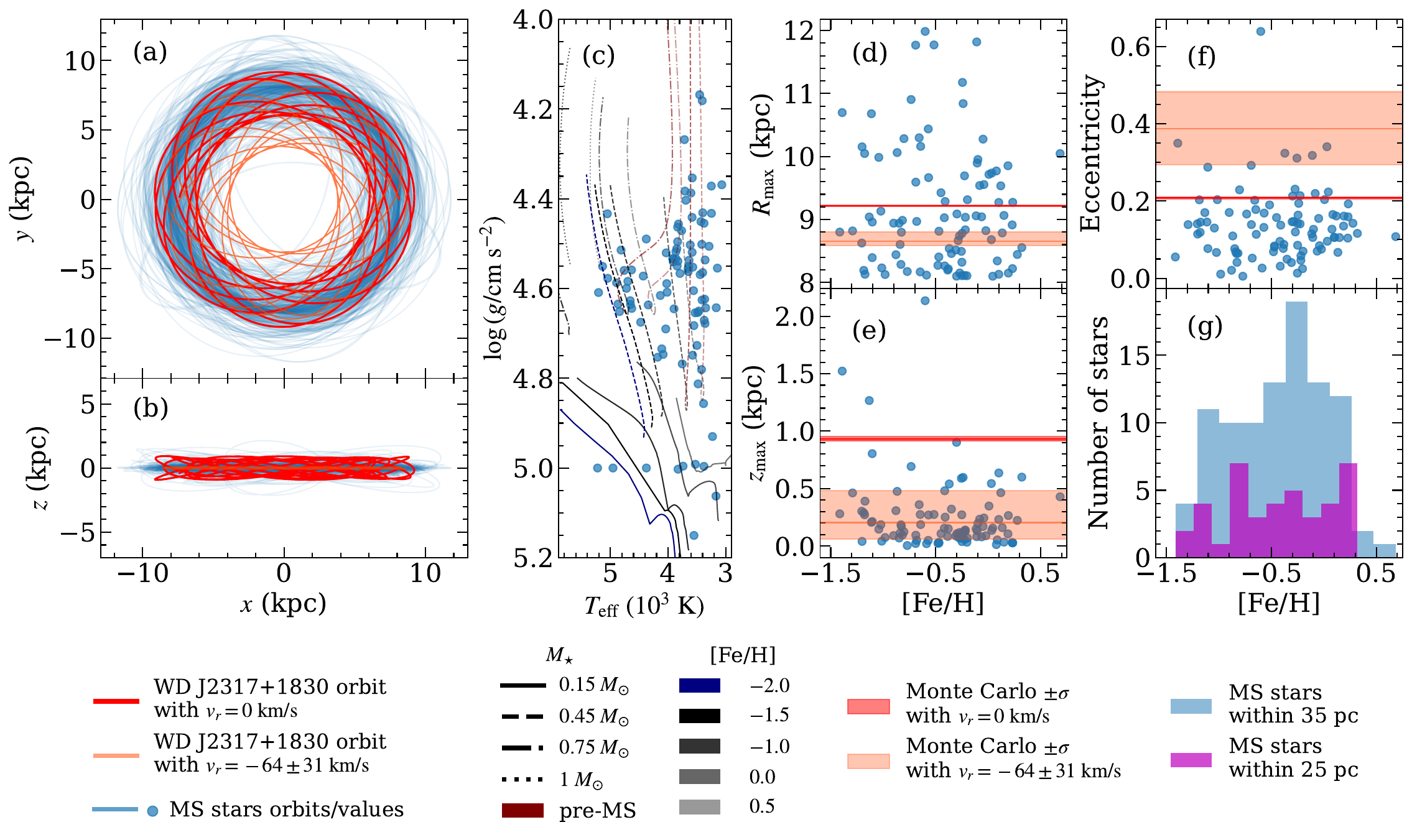}
  \caption{Kinematics of WD J2317+1830 and 95 of its MS neighbors within 35 pc. Panels (a) and (b): Integrated orbits around the center of the Milky Way. Panel (c): $\log(g)$--$T_{\rm{eff}}$ of the MS neighbors along with MIST MS and pre-MS curves for the labeled masses and metallicities. Panels (d), (e), and (f): Kinematic properties $R_{\rm{max}}$, $z_{\rm{max}}$, and eccentricity as scatter points with reported metallicities for the MS neighbors (blue points), compared with the kinematic properties of the integrated orbit of WD J2317+1830 shown as horizontal lines and shaded areas to consider error propagation (red and orange). Panel (g): Metallicity distribution of the MS neighbors of WD J2317+1830 within 35 pc and 25 pc. See text for details in sample selection.
  }
    \label{fig:kinematics}
\end{figure*}

\subsection{Kinematics and Neighbor stars}\label{sec:kinematics}

We used the \texttt{galpy} library \citep{Bovy2015} to integrate the orbit of WD J2317+1830 for 5 Gyr using the proper motions, parallax, and position reported in \citet{Hollands2021}. While they report a radial velocity $v_{r}=25\pm 31\ \rm{km\ s^{-1}}$ from the Li absorption line, they warn about the high uncertainties, as this value is not corrected for gravitational redshift. Taking this effect into account, we correct the radial velocity as $v_{r\rm{, cor}}=v_{r}-v_{g}$ for a gravitational redshift effect of $v_{g}=GM_{\rm{WD}}/cR_{\rm{WD}}\approx89\ \rm{km\ s^{-1}}$. While other systematics might be affecting this measurement \citep{Arseneau2025}, for simplicity, we rely on the correction of the gravitational redshift to add negligible error to our corrected radial velocity. In this analysis, we present the case of the integrated orbit for a fixed $v_{r,\rm{in}}=0$ and $v_{r,\rm{in}}=v_{r\rm{,cor}}$.

For our orbit integration, we used the \texttt{MWPotential14} Milky Way gravitational potential from \citet{Bovy2015}. To include the effect of the measurement errors, we drew 10000 samples based on the parameters of WD J2317+1830, assuming Gaussian error distributions (Monte Carlo sampling), and integrated these samples for 5 Gyr. The red and orange lines in panels (a) and (b) of Figure \ref{fig:kinematics} show part of the path followed by the integrated orbits in the Milky Way for the measured parameters of WD J2317+1830, assuming $v_{r,\rm{in}}=0$ (red) and $v_{r,\rm{in}}=v_{r\rm{, cor}}$  (orange). We see that the orbits follow a path well within the galactic disk plane; this is $z_{\rm{max}}\lesssim1\ \rm{kpc}$ and $R_{\rm{max}}=\sqrt{x^{2}_{\rm{max}}+y^{2}_{\rm{max}}}\lesssim 14\ \rm{kpc}$. Panels (d), (e), and (f) of Figure \ref{fig:kinematics} show in red and orange, for $v_{r,\rm{in}}=0$ and $v_{r,\rm{in}}=v_{r\rm{,cor}}$, the computed $z_{\rm{max}}$, $R_{\rm{max}}$, and eccentricity ($e$) for the measured value (solid lines) and the dispersion within the 16th and 84th percentiles ($\sim\pm 1\sigma$) calculated from the orbits of our 10000 samples.

Considering the median values and errors given by our sampling we obtained $z_{\rm{max}}=0.2^{+0.28}_{-0.14}\ \rm{kpc}$, $R_{\rm{max}}=8.65^{+0.15}_{-0.07}\ \rm{kpc}$, and $e=0.39^{+0.09}_{-0.10}$, for the case of $v_{r,\rm{in}}=v_{r\rm{,cor}}$; and $z_{\rm{max}}=0.93\pm 0.02\ \rm{kpc}$, $R_{\rm{max}}=9.22\pm{0.01}\ \rm{kpc}$, and $e=0.21\pm{0.002}$ for $v_{r,\rm{in}}=0$. We note that these parameters are within values that are typically associated to thin (towards the lowest values) or thick disk stars, i.e., $z_{\rm{max}}\lesssim1$--$3\ \rm{kpc}$ and $e\lesssim0.5$ \citep[e.g.][]{LiZhao2017}. While $R_{\rm{max}}$ does not have a cut where most of the disk and halo stars are differentiated, a $R_{\rm{max}}\gtrsim 14\ \rm{kpc}$ would be a strong indicator of a halo star. In a similar line of thought, a retrograde orbit would also suggest a strong halo candidate \citep[e.g.][]{Koppelman2021}. However, our calculations show a prograde orbit with $L_{z}=1260.53^{+195.09}_{-192.66}\ \rm{kpc\ km\ s^{-1}}$ and $L_{z}=1665.24^{+3.73}_{-3.90}\ \rm{kpc\ km\ s^{-1}}$ for the cases $v_{r\rm{,cor}}$ and $0$ of initial radial velocity.

As an additional test, we computed the kinematics of stars with known $\rm{[Fe/H]}$ in GALAH DR4 \citep{Buder2025}, and proper motions, radial velocities, and parallaxes in Gaia DR3 \citep{Gaia2023} within a radius of 35 pc around WD J2317+1830. While this is not proof of the metallicity of the progenitor of the WD, this should give us information about how well-mixed the disk and halo populations are in the surroundings. In panel (g) of Figure \ref{fig:kinematics}, we see the metallicity distribution of the within-35 pc neighbors of WD J2317+1830. In panel (c) of Figure \ref{fig:kinematics}, we show the $\log{(g)}$ and $T_{\rm{eff}}$ range of these neighbor stars, which we believe are most likely on the MS or at least in the pre-MS, so they might reflect their primordial metallicity. We demonstrate this by plotting MIST evolutionary tracks in the MS and some in the pre-MS \citep{Dotter2016} for the neighbors mass-$\rm{[Fe/H]}$ range. The neighbors were selected to have good measurements of metallicity, $\log{(g)}$, and $T_{\rm{eff}}$ under the standards flagged by the GALAH survey, and good parallax ($\varpi$) measurements with the criterion $\varpi/\sigma_{\varpi}\geq5$, which gave us a total of 95 MS neighbors.

The $\rm{[Fe/H]}$ distribution of the MS neighbors shows a median and $\pm{1\sigma}$ of $\rm{[Fe/H]}=-0.371_{-0.607}^{+0.414}$, which is within the common values for a population relatively close to the solar neighborhood. WD J2317+1830 current Galactic positions are $z=3\ \rm{pc}$, $r=8002\ \rm{pc}$, which is very close to the Galactic plane, and well within one scale height of the thin disk and the thick disk \citep[e.g.][]{LiZhao2017}. This metallicity statistic is then expected because within the solar neighborhood, around $12\%$ of stars are thick disk and $\sim 0.5\%$ are halo stars \citep[e.g.][]{Juric2008}, which combined with $\rm{[Fe/H]}\sim -0.1$--$-0.2$ thin disk average metallicities, $\rm{[Fe/H]}\sim -0.5$ for the thick disk, with a less populated metallicity-poor tail, and $\rm{[Fe/H]}\sim -1.5$ for the halo, all of them with dispersions of orders of 0.2 to 0.3 dex \citep[see][and references therein]{Mori2024}; gives a distribution peaking around thin disk average metallicities with a relatively pronounced skewness to lower metallicities, as seen in Galactic surveys \citep{Buder2019}.

Panels (a) and (b) of Figure \ref{fig:kinematics} show the integrated orbits of the MS neighbors in blue for comparison with WD J2317+1830, while panels (d)-(f) show their values of $R_{\rm{max}}$, $z_{\rm{max}}$, and $e$ scattered as a function of $\rm{[Fe/H]}$. We see that an order of 6 stars have $z_{\rm{max}}\sim 1$-$3\ \rm{kpc}$, which also have $\rm{[Fe/H]}\lesssim-0.5$, and about 8 have $e\gtrsim0.3$, with 4 of them with $\rm{[Fe/H]}\lesssim-0.5$. While these features in $\lesssim10\ \%$ of the MS neighbors do not necessarily associate them with the thick disk or halo, they are more likely to be from those populations given the distribution of these parameters in larger samples \citep{Koppelman2021}. Then, we can argue that the kinematics of the MS neighbors show evidence of a mixing of disk and halo stars at the level of regular solar neighborhood stars, which makes WD J2317+1830 at most $\sim 0.5\%$ likely to be a halo star and $\sim 12\%$ likely to be in the thick disk.

While halo and thick disk stars in large samples exhibit a percentage of low-metallicity stars $\rm{[Fe/H]}\leq-2.5$, for the claim of \citet{Kaiser2025} about the primordial gas of WD J2317+1830 in the range $-3.5\leq\rm{[Fe/H]}\leq-2.5$ to be correct, the probability narrows close to 0 for a system with total age of $7$--$10\ \rm{Gyr}$. Many studies show that thick-disk stars with $\rm{[Fe/H]}\lesssim-2$ are mostly older than 10 Gyr  \citep[e.g.][]{Bensby2014, Miranda2016}. For the halo most stars $\rm{[Fe/H]}\lesssim-2.5$ show average ages of $\gtrsim 12\ \rm{Gyr}$ \citep[e.g.][]{Bonaca2020}. Such old ages are even associated with stars in both populations with very low metallicity, but very disk-like orbits \citep{Xu2025}.

A study by \citet{Carter2021} analyzed metal-poor stars from a sample of $\sim 43000$ thick disk stars in the H3 survey, and found $\sim1200$ with $\rm{[Fe/H]}<-1.5$, $\sim 500$ with $\rm{[Fe/H]}<-2$, and $83$ with $\rm{[Fe/H]}<-2.5$. They also reported ages for a subsample that contains around 15\% of the stars with $\rm{[Fe/H]}<-2$. When including stars with large errors in the measurements, about 5 have metallicity $-3<\rm{[Fe/H]}<-2.5$ and are $<10\ \rm{Gyr}$ old, and no stars are in that metallicity-age range when considering errors $\lesssim 1\ \rm{Gyr}$. For the bin $-2.5<\rm{[Fe/H]}<-2$, other 5 appear below $<10\ \rm{Gyr}$ with big errors and only 1 or 2 when the error is the more accurate cut. So, a rough probability for WD J2317+1830 to be simultaneously a thick disk star with a $-3.5\leq\rm{[Fe/H]}\leq-2.5$ progenitor and be younger than 10 $\rm{Gyr}$ is $0\%$ to $\lesssim 0.005\%$, and just $\sim 0\%$ if younger than $8\ \rm{Gyr}$.

A study by \citet{Plotnikova2022} in very metal-poor stars in the halo shows a slightly less rare frequency. They measured ages for 28 stars in the  $\rm{[Fe/H]}<-1.5$ range, resulting in between 1 and 3 younger than 10 $\rm{Gyr}$ with $-3.5\leq\rm{[Fe/H]}\leq-2.5$, and at least 1 younger than $8\ \rm{Gyr}$, depending on the method used. Simulation-based analysis also suggest that $\sim 80\%$ of metal-poor stars in the range $\rm{[Fe/H]}\lesssim-1.5$ formed more than 10 $\rm{Gyr}$ \citep{BekkiChiba2001}. Having this into account we narrow again a $\lesssim 0.005\%$ probability for WD J2317+1830 to be a halo star with $-3.5\leq\rm{[Fe/H]}\leq-2.5$ progenitor and, at the same time, be about 8-10 $\rm{Gyr}$ old.

\subsection{Abundance Match and accretion rates}
\begin{figure*}
    \includegraphics[width=0.999\textwidth]{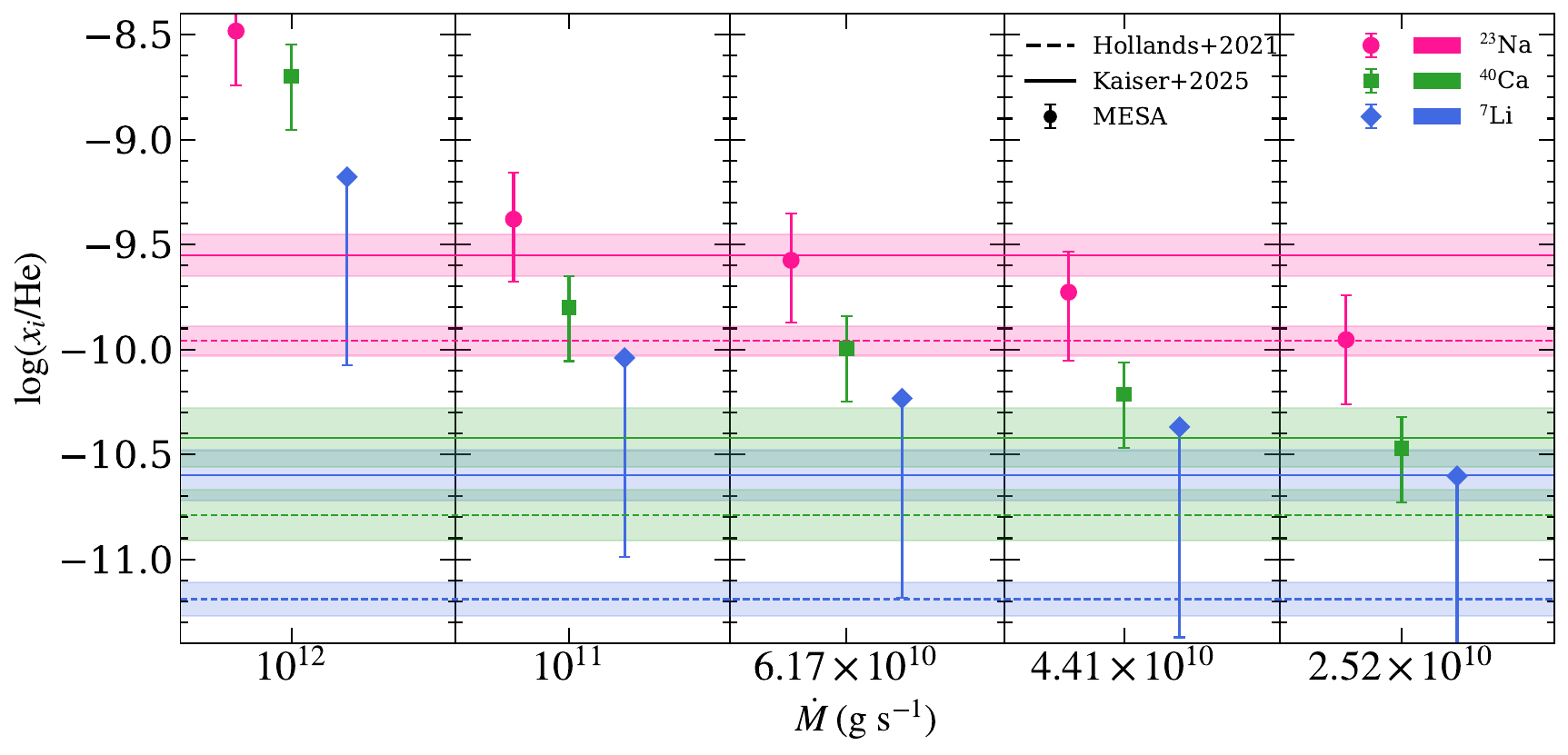}
  \caption{Surface abundances of Li (blue), Na (magenta), and Ca (green) in logarithmic number fraction $\log(x_{i}/\rm{He})$ found when our accreting WD model reaches $\log{\rm{(H/He)}}=-0.2$ (as reported in \citealt{Kaiser2025}). Each panel represents a case for a constant accretion rate labeled on the x-axis. For this case, each accreted mass fraction from a BD companion is computed using Equation \eqref{eq:acc_BD} with $f_{\rm{SB}}=0.41$, and abundances from AGB and pre-MS are computed from the model with initial parameters $M_{i}=4.8M_{\odot}$ and $\rm{[Fe/H]}=-1.5$. The error bars in the scatter points are computed assuming different abundances from AGB and pre-MS depending on stellar evolution-motivated cases for each element (see text for details). Model points are compared to the observed values of \citet{Hollands2021} and \citet{Kaiser2025} shown as horizontal lines with their errors as shaded areas.
  }
    \label{fig:1.5b}
\end{figure*}

If WD J2317+1830 is a metal-poor thick disk or a halo star, we consider, based on the analysis in Section \ref{sec:kinematics}, that it is more likely to have a progenitor metallicity of at least $\rm{[Fe/H]}\approx-1.5$. To test our hypothesis of a post-common envelope BD polluting the WD, we used Equation \eqref{eq:acc_BD} to determine the material that would be accreted from a BD companion with such initial metallicity, and species fractions $X_{i,\rm{preMS}}$. We also set $X_{i,\rm{AGB}}$ from the AGB model of initial values $M_{i}=4.8\ M_{\odot}$ and $\rm{[Fe/H]}=-1.5$. For the accretion in the CEE, we set $f_{\rm{SB}}=0.41$, which is a conservative value considering that, in our tests shown in Section \ref{sec:CEE}, this is achieved between 1--10$\times$ the Eddington limit as an upper limit for the BD accreting in CEE (Figure \ref{fig:CEE}), and considering that Bondi accretion is only $50\%$ efficient in our simulations. These assumptions are not far from what studies with hydrodynamic simulations have shown for CEE; \citet{MacLeogRamirez-Ruiz2015} found that a Jupiter-like object would accrete close to BHLA ($\sim0.8 \dot{M}_{\rm{BHL}}$) in CEE. Additionally, simulations by \citet{Chamandy2018} found that the Eddington limit might be surpassed by factors of $10^{2}$-$10^{5}$ (for companions of $0.01$--$1\ R_{\odot}$) if the flow is relatively steady during CEE.

We proceed as shown in Section \ref{sec:WDpoll}; we started accreting species mass fractions $X_{i}$ as given by Equation \eqref{eq:acc_BD} onto the WD at about $T_{\rm{eff}}\sim 5400\ \rm{K}$, a higher value than the measured value. This is because we showed that no steady state is reached as we accrete H-rich material that modifies the convection zone and composition of the WD surface. As the WD cools and its atmosphere changes, when matching a surface value of $\log{\rm(H/He)}$ similar to the one in the literature, our model of WD J2317+1830 shows an effective temperature close to the observed value, $T_{\rm{eff}}=4200$-$4600\ \rm{K}$ \citep[e.g.][]{Hollands2021, Kaiser2025}.

To estimate appropriate accretion rates onto the WD, we assume that, at most, the BD radius fills its Roche Lobe $R_{\rm{BD}}\approx R_{L}$ (Roche Lobe overflow, RLOF). Then, for $q\ll1$ in Equation \eqref{Rl}, a circular orbit with orbital angular momentum $J_{\rm{orb}}=m_{\rm{BD}}M_{\rm{WD}}\sqrt{Gr/(m_{\rm{BD}}+M_{\rm{WD}})}$, total mass $m_{\rm{BD}}+M_{\rm{WD}}$ conserved, and an almost flat mass-radius relation for the BD, i.e., $R_{\rm{BD}}\propto m_{\rm{BD}}^{n}$ with $n\approx0$, we get the time derivatives
\begin{equation}\label{rdot,jdot}
    \frac{\dot{r}}{r}=-\frac{1}{3}\frac{\dot{m}_{\rm{BD}}}{m_{\rm{BD}}};\ 
    \frac{\dot{J}}{J}=\frac{\dot{m}_{\rm{BD}}}{m_{\rm{BD}}}+\frac{1}{2}\frac{\dot{r}}{r}.
\end{equation}
If the angular momentum loss is only driven by gravitational radiation,
\begin{equation}\label{eqJj}
    \frac{\dot{J}}{J}=-\frac{32}{5}\frac{G^{3}M_{\rm{WD}}m_{\rm{BD}}(M_{\rm{WD}}+m_{\rm{BD}})}{c^{5}r^{4}},
\end{equation}
taking $M_{\rm{WD}}\gg m_{\rm{BD}}$ and $\dot{M}_{\rm{L,acc}}=-\dot{m}_{\rm{BD}}$, gives,
\begin{equation}\label{Mwd,acc}
    \dot M_{\rm L,acc}\simeq5.7\times10^{10}\ {\rm g\,s^{-1}}\;\left(\frac{M_{\rm WD}}{M_\odot}\right)^{2}\left(\frac{m_{\rm BD}}{M_J}\right)^{2}\left(\frac{r}{R_\odot}\right)^{-4}.~
\end{equation}
For values of $m_{\rm BD}\approx13$--$30\ M_{\rm{J}}$, $r\approx0.5$--$1\ R_{\odot}$, and  $M_{\rm{WD}}\approx 1.03M_{\odot}$ Equation \eqref{Mwd,acc} gives $\dot M_{\rm acc}\approx10^{13}$--$10^{14}\ {\rm g\ s^{-1}}$. Given the ideal angular momentum loss and mass conservation assumptions in our calculations, we take this accretion rate as an upper limit.

In Figure \ref{fig:1.5b} we show the surface $\log(x_{i}/\rm{He})$ values of Li, Na, and Ca after accreting for a few $10^{5}\ \rm{yr}$ for accretion rates between $\dot M_{\rm acc}\approx10^{10}$--$10^{12}\ {\rm g\ s^{-1}}$; where $\log(x_{i}/{\rm{He}})=\log(X_{i}/X_{\rm{He}})-\log{(A_{i}/A_{\rm{He}})}$, with $A_{i}$ the number of nucleons of the species $i$. The reported Li (blue diamond), Na (pink circle), and Ca (green square) are the surface values in our models when the surface H/He ratio matches the value $\log(\rm{H}/\rm{He})=-0.2$ reported by \citet{Kaiser2025}. 

The error bars for our models in Figure \ref{fig:1.5b} are constructed by modifying $X_{i,\rm{preMS}}$ of Li, Na, and Ca for $[\rm{Fe/H}]=-1.5$ or modifying $X_{i,\rm{AGB}}$. For the case of Li, the upper bar is made assuming $X(^{7}\rm{Li})_{\rm{preMS}}\approx3\times10^{-9}$, which is close to the BBN value ($A(\rm{Li})=2.7$, \citealt{PlanckCollaboration2016}), while the lower value is obtained setting $X(^{7}\rm{Li})_{\rm{AGB}}\approx 10^{-8}$, which is about one order of magnitude smaller than the peak in our AGB models, which is realistic considering that the peak decays to such values in a few $10^{4}\ \rm{yr}$ (Figure \ref{fig:tp_agb}). For Na we consider that the reaction $^{22}\rm{Ne}(p,\gamma)^{23}Na$ is poorly constrained in AGB stellar modelling \citep[e.g.][]{VenturaDAntona2005, VenturaDAntona2011}, then for the upper and lower limits we take in our AGB abundances $X(^{23}{\rm{Na})_{AGB,range}}=X(^{23}{\rm{Na}})\pm X(^{22}{\rm{Ne}})$, so we either convert all the $^{22}{\rm{Ne}}$ into Na, or $^{22}{\rm{Ne}}$ is doubled at the cost of reducing Na. For Ca, we consider that it remains practically unchanged during the whole stellar evolution, and we assume that it might depend on the $\alpha$-enrichment of the environment where the star is formed, so the range spans Ca values for $[\alpha/\rm{Fe}]=0.0$ to $+0.4$, with the reported point at $[\alpha/\rm{Fe}]=+0.25$.

We note that for accretion rates of a few $10^{10}\ {\rm g\ s^{-1}}$, our model provides a very good agreement with the observed values of Li, Na, and Ca from \citet{Hollands2021} and \citet{Kaiser2025}. Since these accretion rates are below our provided limit, it would indicate that if a BD companion is providing the material, it might not be filling its Roche Lobe, but can still be close to it. \citet{Ritter1988} proposed that accretion would still occur before RLOF as less dense material from the surface of the donor is removed and reaches the first langrangian point as the orbit shrinks. Under this assumption, the orbit must shrink by $\Delta{r}=H_{P,\rm{BD}}\ln(\dot{M}_{\rm{acc,2}}/\dot{M}_{\rm{acc,1}})$ to reach $\dot{M}_{\rm{acc,2}}$ from $\dot{M}_{\rm{acc,1}}$, where $H_{P,\rm{BD}}$ is the pressure scale height of the BD, which is on the order of a few km. Integrating $\Delta{r}$ as a function of time combining Equations \eqref{rdot,jdot} and \eqref{eqJj}; for $\Delta{r}\sim H_{P,\rm{BD}}$ of a few km and $M_{\rm{BD}}\sim 13$--$30\ M_{\rm{J}}$, we find that $\dot{M}$ would increase by an order of magnitude every $\sim 10^{4}$--$10^{5}\  \rm{yr}$ before reaching $R_{\rm{BD}}\approx R_{L}$.

Our model also assumes that the accretion must have been happening for a time that, in practice, makes the atmosphere of WD J2317+1830 He-rich, this also assuming even more H-deficiency when start accreting. This means that accretion should not have occurred for a long time; specifically, around $<8\ \rm{Gyr}$ considering the WD cooling time. Looking at Figures \ref{fig:EbEo} and \ref{fig:CEE}, we see that envelope ejection might be possible before reaching the tidal disruption radius by a distance difference of $\sim 0.1$--$2\ R_{\odot}$. As an example, considering a $M_{\rm{BD}}=30\ M_{\rm{J}}$, if the envelope is ejected leaving the system with an orbital separation of $r=1.15\ R_{\odot}$, it would take around $8\ \rm{Gyr}$ to shrink the orbit through gravitational radiation to $R_{L}+\epsilon\approx0.61\ R_{\odot}$, for an $\epsilon$ of hundreds to thousands of km.

\subsection{Photometry fitting}
\begin{figure}
    \includegraphics[width=0.5\textwidth]{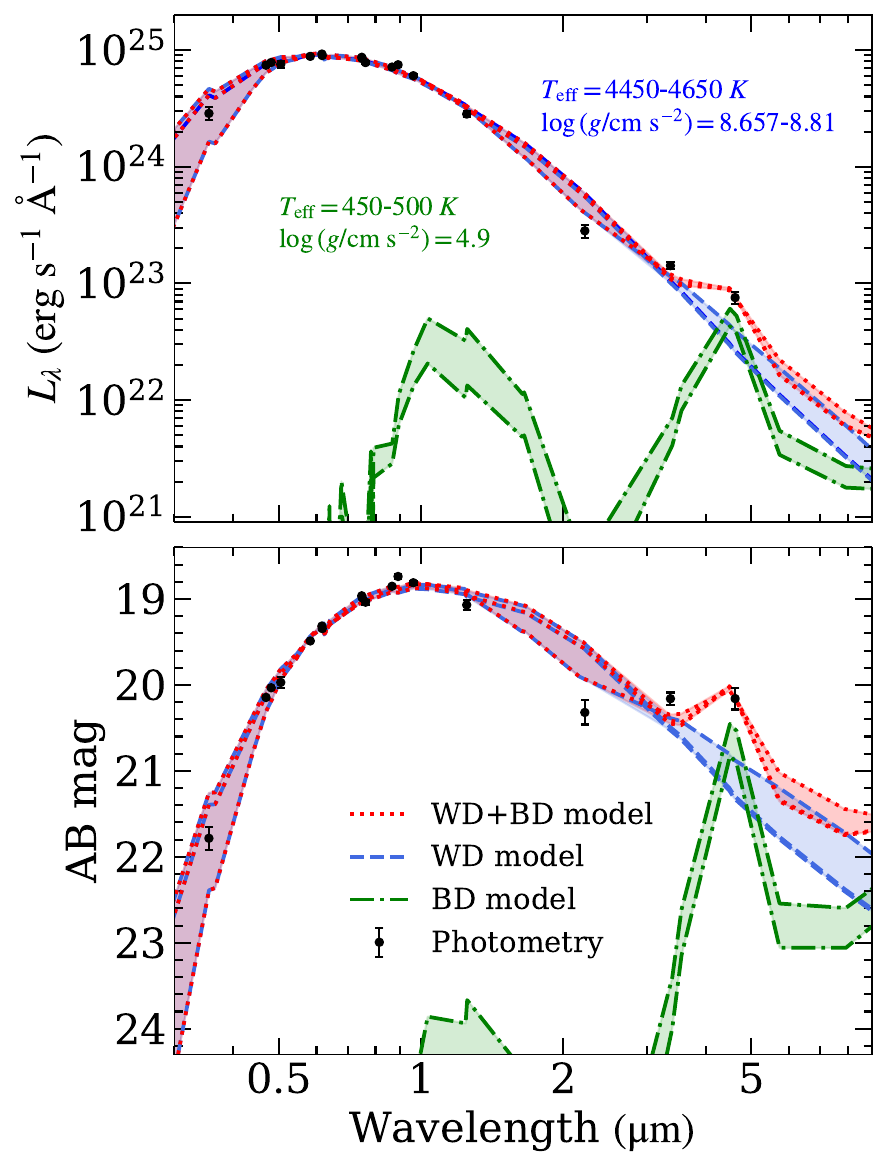}
  \caption{Best photometry-fitted models for a WD+BD model considering synthetic WD photometry computed from models based on \citet{Blouin2018} and synthetic BD photometry obtained from the Sonora models of \citet{Marley2021}, compared to photometry points from Figure 3 and Extended Data Figure 1 of \citet{Hollands2021} (black points). Red dotted curves show the best WD+BD combined models, blue dashed curves show the WD component, and green dashed-dotted curves show the BD part. Three curves are shown in each case, considering three different WD masses of $1$, $1.05$, and $1.1 M_{\odot}$ (see text for details).
  }
    \label{fig:phot}
\end{figure}
As an additional test of our WD+BD theory, we use the photometry data from Gaia, SDSS, Pan-STARRS, UKIRT, and WISE reported by \citet{Hollands2021} to fit synthetic photometry points that include the contribution from a WD similar to WD J2317+1830 and a BD model. To do this, we use WD synthetic photometry based on \citet{Blouin2018} \citep[see also][]{HolbergBergeron2006, Tremblay2011, Bergeron2011, Bedard2020}\footnote{Available at \href{https://www.astro.umontreal.ca/~bergeron/CoolingModels/}{astro.umontreal.ca/$\sim$bergeron/CoolingModels}} for H-rich and He-rich atmospheres, masses of $1 M_{\odot}$, $1.05 M_{\odot}$, and $1.1 M_{\odot}$; and $T_{\rm{eff}}=4000$--$5000\ \rm{K}$. For the BD synthetic photometry, we use the Sonora models \citep{Marley2021} for BDs in the range of $\log({\rm{g}})=4$--$5.5$, $T_{\rm{eff}}=300$--$1450\ \rm{K}$, and $\rm{[Fe/H]}=-0.5$, the lowest metallicity available in the grid of models.

To fit the observed photometry to our synthetic data, we converted all magnitudes into luminosity per wavelength $L_{\lambda}$, and for every set of combined WD+BD model in our grids we took the ones with the smallest values of $\chi^{2}=\sum_{\rm{i}}[L_{\lambda,\rm{obs},i}-(L_{\lambda,\rm{WD},i}+L_{\lambda,\rm{BD},i})]^{2}/\sigma^{2}_{L{\lambda,\rm{obs},i}}$, for $L_{\lambda,\rm{obs},i}$ and $\sigma_{L{\lambda,\rm{obs},i}}$ the measured values and errors at a band $\rm{i}$, $L_{\lambda,\rm{WD},i}$ and $L_{\lambda,\rm{BD},i}$ the corresponding WD and BD synthetic photometry at the given band. Additionally, we systematically eliminated the cases with unphysical fits when selected as best fit; for example, BDs at less than $400\ \rm{K}$ with  $\log({\rm{g}})=5.5$ are not consistent with Sonora BD cooling curves in a range of $10\ \rm{Gyr}$.

Figure \ref{fig:phot} shows the best photometry fit for our H-rich and He-rich WD models + a BD connected by a shaded area. Since these WD models assume $M_{\rm{H}}/M_{\rm{WD}}=10^{-4}$ and $M_{\rm{H}}/M_{\rm{WD}}=10^{-10}$, respectively, we assume that something in between might represent WD J2317+1830, which, according to \citet{Kaiser2025}, might have $M_{\rm{H}}/M_{\rm{WD}}=2\times10^{-9}$. The best H-rich WD+BD model is a $1.1\ M_{\odot}$ WD at $T_{\rm{eff,WD}}=4650\ \rm{K}$, and a BD with $\log({g})=4.9$ and $T_{\rm{eff,BD}}=450\ \rm{K}$; for the He-rich we get a $1\ M_{\odot}$ WD at $T_{\rm{eff,WD}}=4450\ \rm{K}$ and a BD with $\log({g})=4.9$ and $T_{\rm{eff,BD}}=500\ \rm{K}$. We also show the second-best He-rich model, which corresponds to a $1.05\ M_{\odot}$ case and has the same BD properties but $T_{\rm{eff,WD}}=4600\ \rm{K}$.

Given the closeness of the system, $T_{\rm{eff,BD}}$ must come from an emission that considers the internal BD effective temperature $T_{\rm{eff,int}}$ plus an irradiated component. So, to know an estimate of the BD intrinsic effective temperature $T_{\rm{eff,int}}$, we use a simplified model of irradiated substellar objects assuming albedo $A_{B}=0$, and $T_{\rm{eff,BD}}$ in our model as an average value, i.e., non-specific to day- or night-side. Considering everything in the system emits and absorbs as a blackbody, the absorbed luminosity from the WD $L_{\rm{abs}}=\pi R^{2}_{\rm{BD}}f_{\rm{WD}}$, with flux $f_{\rm{WD}}=L_{\rm{WD}}/4\pi r^{2}=(R^{2}_{\rm{WD}}/r^{2})\sigma_{\rm{SB}}T^{4}_{\rm{eff,WD}}$, intrinsic BD luminosity $L_{\rm{BD,int}}=4\pi R^{2}_{\rm{BD}} \sigma_{\rm{SB}}T^{4}_{\rm{eff,int}}$, and energy conservation of the total emission of the BD $4\pi R^{2}_{\rm{BD}} \sigma_{\rm{SB}}T^{4}_{\rm{eff,BD}}=L_{\rm{BD,tot}}=L_{\rm{abs}}+L_{\rm{BD,int}}$ gives
\begin{equation}\label{teff,int}
    T_{\rm{eff,int}}=\left(T^{4}_{\rm{eff,BD}}-\frac{1}{4}\frac{R^{2}_{\rm{WD}}}{r^{2}}T^{4}_{\rm{eff,WD}}\right)^{1/4}.
\end{equation}

By taking that Equation \eqref{teff,int} would approximately give us $T_{\rm{eff}}$ of an isolated cooling BD, we combine it with Sonora cooling models to estimate a BD mass given our best fit models. For $T_{\rm{eff,WD}}=4650\ \rm{K}$ and $T_{\rm{eff,BD}}=450\ \rm{K}$ , at an age $t_{\rm{BD}}\approx{t_{\rm{WD}}}\approx 8\ \rm{Gyr}$, the effective temperature of an isolated BD matches the one given by Equation \eqref{teff,int}, $T_{\rm{eff,int}}=T_{\rm{iso,BD}}(t_{\rm{BD}})$, at an orbital separation $r=0.875R_{\odot}$ for a BD mass $m_{\rm{BD}}=13M_{J}$, and at $r=1.75R_{\odot}$ for $m_{\rm{BD}}=23M_{J}$. For the same age condition, but $T_{\rm{eff,WD}}=4450\ \rm{K}$ and $T_{\rm{eff,BD}}=500\ \rm{K}$, we get that $T_{\rm{eff,int}}=T_{\rm{iso,BD}}(t_{\rm{BD}})$, when $r=0.62R_{\odot}$ for $m_{\rm{BD}}=13M_{J}$, and $r=0.96$--$1.4R_{\odot}$ for $m_{\rm{BD}}=25$--$28M_{J}$. Trying to fit larger masses resulted in  $T_{\rm{eff,int}}<T_{\rm{iso,BD}}(t_{\rm{BD}})$, or $r>2R_{\odot}$ which seems unreasonable given or CEE analysis. From all these cases, the isolated BDs with the closest gravity to our models are given by the range $m_{\rm{BD}}=25$--$28M_{J}$, where $\log{(g)}=4.88$--$4.95$.

\section{Summary and Discussion}\label{sec:discussion}
We present a scenario in which the pollution of Li, Na, and Ca in WD J2317+1830 is explained through the accretion of material from a BD companion that survived CEE (Figure \ref{fig:1.5b}). This scenario effectively explains the high Li and Na abundances of the system by allowing the BD to accrete Li-rich (and Na-rich) material from the TP-AGB during CEE. This is supported by the idea that the intermediate-mass ($\sim 5 M_{\odot}$) progenitor star of WD J2317+1830 is predicted to have experienced Li-enhancement during the TP-AGB \citep[e.g.,][]{DAntonaVentura2019}. 

This scenario also shows that the progenitor metallicity of the system can be higher than previously claimed by \citet{Kaiser2025}, who proposed that the pollution of WD J2317+1830 was a consequence of accreting primordial material that originated at $-3.5\lesssim\rm{[Fe/H]}\lesssim -2.5$. We expect such low metallicities to be associated with a very old system with $\sim 12\ \rm{Gyr}$; then, given the total age of WD J2317+1830, $\lesssim 10\ \rm{Gyr}$, we argued that the scenario of \citet{Kaiser2025} might be very unlikely given the absence of relatively young stars with such metallicities \cite[e.g.][]{Bonaca2020, Plotnikova2022}. Our WD+BD model instead shows that a more suitable metallicity of $\rm{[Fe/H]}\approx -1.5$ is enough to explain the system. We support our argument with a kinematic analysis of WD J2317+1830 and the kinematics and metallicity of its neighbor MS stars within 35 pc (Section \ref{sec:kinematics}). We show that the neighborhood of WD J2317+1830 resembles a mix of populations of disk and halo stars very similar to the solar neighborhood; then we estimated $\lesssim 0.005\%$ chance for WD J2317+1830 to simultaneously be a halo star, with an age $\lesssim 10\ \rm{Gyr}$, and have originated at $-3.5\lesssim\rm{[Fe/H]}\lesssim -2.5$, and closer to $0\%$ chance if it is a disk star.

For CEE, we predict that a BD-type object must have a mass of $13$--$60M_{\rm{J}}$ to provide enough orbital energy to eject the AGB envelope before tidal disruption (Figure \ref{fig:EbEo}). While, in general, a fraction of about $\lesssim 40\%$ of the orbital energy is predicted to be enough to explain most known WD+BD systems, some extra energy source is needed to explain the cases with high mass ratios or very short periods \citep{ZorotovicSchreiber2022, SantosGarcia2026}. We showed that the latter is more suitable in our case since, without some important fraction of recombination energy, the object needed to eject the AGB envelope is close to the Li-burning limit for BDs ($\gtrsim60M_{\rm{J}}$). While recombination is a promising source of energy, especially He recombination for massive stars \citep[e.g.,][]{Ivanova2015, IvanovaNandez2016, Reichardt2020}, some other triggers for envelope ejection, such as several SBs being engulfed, have been proposed \citep{Chamandy2021}. This might be possible since multiple planets/SBs have been detected in B-type stars (progenitors of massive WDs), with one of the most extreme cases, $\mu^{2}\rm{Sco}$, a $9M_{\odot}$ star with two BD-type companions \citep{Squicciarini2022}.

We predict that, the BD must have accreted $\sim 40\%$ of its original mass during CEE to reach a significant Li-enhancement. This value is achievable if some super-Eddington accretion of up to $\lesssim10$ times the Eddington limit is allowed, with a BD accreting through BHLA with an efficiency of $50\%$. We consider this to be roughly conservative, since numerical simulations show that SBs can accrete very close to BHLA \citep[$>80\%$ of BHLA][]{MacLeogRamirez-Ruiz2015} and accretion $\gg100$ times the Eddington limit can be achieved in certain ideal conditions \citep{Chamandy2018}. While this increase in the mass of the BD is necessary to have a significantly Li-rich (and Na-rich) BD that later accretes onto a WD, this value can be smaller if the mixing of Li (and Na) compared to Ca is not homogeneous inside the BD. This can occur if the BD is cool enough because molecules containing Ca condense and rain out the BD surface at higher temperatures than those containing Li and Na \citep[see][]{BurrowsSharp1999, Marley2021}.

From abundance analysis, we derived an accretion rate $\dot{M}$ of a few $\sim10^{10}\ \rm{g\ s^{-1}}$ onto WD J2317+1830. We show that in our WD+BD model the convection zone of the WD is changing and the surface abundances do not reach a steady state (Figures \ref{fig:convacc} and \ref{fig:vdif}), and then, this accretion rate would only be a model-based estimation that depends on assuming a certain initial H mass in the WD. Given that there are no other observational constraints for the accretion, we consider this only a safe estimate. WD J2317+1830 does not exhibit any CV-like feature (e.g., transient nova bursts); therefore, accretion might be at least lower than the RLOF, which we estimate to be $\sim10^{13}$--$10^{14}\ \rm{g\ s^{-1}}$, as long as material can be removed from the BD less dense outermost layers. 

Our estimated $\dot{M}$ is similar to the upper-limit accretion rate constrained for the WD+BD system NLTT5306 ($\sim10^{11}\ \rm{g\ s^{-1}}$), whose BD is likely not filling its Roche Lobe \citep{Longstaff2019}. In NLTT5306, accretion is proposed to be magnetically channeled and might be possible even for under-kG magnetic fields. This could also be the case if our WD+BD model can explain WD J2317+1830. The system is old enough for any internal magnetic field to diffuse out to the WD surface, and since more than $90\%$ of its core is crystallized, such a field might be frozen in by the high conductivity of the crystal \citep[e.g.][]{Castro-Tapia2024b, Castro-Tapia2026}. Since no Zeeman splitting is detected in WD J2317+1830, a hypothetical magnetic field might be at most a few hundred kG \citep{BagnuloLandstreet2018}. Such a magnetic field strength could easily originate from compositional instabilities during crystallization \citep{Castro-Tapia2024, Castro-Tapia2024b, Fuentes2024}.

By fitting synthetic photometry of combined WD \citep{Blouin2018} and BD \citep{Marley2021} models, we showed that the infrared excess in WD J2317+1830 can be explained by a BD companion with masses in the range $13$--$28M_{J}$. This implies that, if our hypothesis is correct, this system would have the highest mass ratio among short-period WD+BD systems. For comparison, among the WD+BD known systems in a close orbits, the one with the highest mass ratio is WD 0837+185, with a $0.798M_{\odot}$ WD and a $25$--$30M_{J}$ BD \citep{Casewell2012}. The current orbital separation of the components of WD 0837+185 is $\sim 1.3 R_{\odot}$, which is within the range where we predict a BD companion might have ejected the envelope of the AGB progenitor of WD J2317+1830. \citet{Casewell2012} constrained the progenitor mass of WD 0837+185a  to be $3.5$--$3.7 M_{\odot}$; therefore, as the binding energy is very similar for AGB masses between $2$--$10M_{\odot}$ \citep{XuLi2010}, the system might have formed in similar conditions as the one proposed to explain WD J2317+1830. 

The high mass of WD J2317+1830 can be the product of a merger; in such a case, its total age from single stellar evolution might be underestimated and could make the system more likely to have originated in a very low-metallicity environment, as suggested by \citet{Kaiser2025}. While we cannot discard this possibility, the absence of pollution in most massive white dwarfs that likely descend from mergers might suggest no long-term survivability of planetary systems around merger products \citep{OuldRouis2026}. Numerical simulations also show that ejection of planetary objects increases in evolving binaries \citep{VerasTout2012}. Distillation of $\rm{^{22}Ne}$ can also lead to underestimation of cooling ages \citep{Blouin2021, Bedard2024}; however, this is expected to be more common in solar to super-solar progenitor metallicities for single WDs \citep{Barrientos2025}.

We cannot rule out any of the scenarios proposed to explain the particular accreted material onto WD J2317+1830, and follow-up observations might help to reveal if a BD companion is the most suitable option. WD J2317+1830 has no photometric or radial velocity variability reported in the literature, and such features can remain undetectable if the system is close to a face-on inclination. It is clear that WD J2317+1830 is a unique polluted WD (with or without a companion), and more data and analysis might reveal evidence of unusual stellar evolution processes.

\begin{acknowledgments}
M.C.-T. thanks Sydney Jenkins for useful discussions during her visit to Montreal, and all the welcoming people that participated in the 24th European Workshop on White Dwarfs, who indirectly contributed through interesting conversations and sharing their work with the community. M.C.-T. is supported by the Fonds de recherche du Québec - Nature et technologies through a doctoral scholarship (\href{	https://doi.org/10.69777/366094}{DOI:10.69777/366094}) and is a member of the Centre de Recherche en Astrophysique du Québec (AstroQuébec). 
\end{acknowledgments}

\bibliographystyle{aasjournal}

\end{document}